# Buckling-PIKAN: An energy-based Kolmogorov–Arnold network for post-buckling analysis

Fanbo Gao[1], Huichao Liu[2], Yilun Liu[1], Yan Chen[1*]

*[1] Laboratory for multiscale mechanics and medical science, SV LAB, School of Aerospace, Xi'an Jiaotong University, Xi'an 710049, China*

*[2] College of Engineering, Peking University, Beijing 100871, China*

** Corresponding author. E-mail: yanchen@xjtu.edu.cn*

**Abstract**

Post-buckling drives slender solids from smooth global waves near onset to localized curvature, wrinkling patterns, snap-back, or kink bands. Capturing this progression along a chosen equilibrium branch requires a displacement field whose spatial scales adapt with load. We present Buckling-PIKAN, an energy-based Kolmogorov–Arnold network built on trainable sinusoidal edge functions whose frequencies and phases evolve during total potential energy minimization, paired with hard kinematic boundary constraints and incremental continuation. Across simply supported, clamped, and periodic Euler–Bernoulli beams, Buckling-PIKAN detects first-mode buckling onset within 0.625% of the theoretical critical strain in all 45 runs. On representative fifth- and eighth-order simply supported paths, all three tested KAN bases match finite-element loads within 0.10% near onset, whereas a standard multilayer perceptron overshoots by up to 7.64% and 15.92%. Retaining the same sinusoidal edge architecture across two- and three-dimensional structures, Buckling-PIKAN resolves membrane-force and bending-energy redistribution in compressed square plates, spot, stripe, and labyrinth wrinkle morphologies in supported films, snap-back and diamond buckling in imperfect cylindrical shells, and thickness-dependent arching, folding, and kink localization in layered van der Waals solids. These results show that trainable sinusoidal KANs provide a compact, differentiable variational framework for nonlinear post-buckling across slender thin-walled structures and coupled interaction energies.

# 1. Introduction

The stability of slender solids has been a central problem in solid mechanics since Euler (Timoshenko and Gere, 1961), and buckling remains a primary limit on the load-carrying capacity of columns, plates, and shells. How a structure responds past that critical load determines whether it sustains further compression or collapses abruptly (Timoshenko and Gere, 1961; Hutchinson and Thompson, 2018), and this behavior varies sharply with geometry. An end-shortened elastic strip, for example, can sustain two distinct buckled equilibria (Gomez et al., 2017; Fig. 1a), whereas an ideal Euler column within von Kármán kinematics accommodates further end-shortening through transverse deflection at its critical axial load (Timoshenko and Gere, 1961). A thin compressed plate similarly buckles into a smooth wave (Wysmulski, 2025; Fig. 1b), yet it sustains substantial additional load as membrane stresses redistribute toward its supported edges, as captured by the effective-width concept (von Kármán et al., 1932; Walker, 1969). An axially compressed cylindrical shell behaves very differently: closely spaced buckling modes and strong imperfection sensitivity often trigger sudden collapse well below the classical critical load (Southwell, 1914; Hutchinson and Thompson, 2018; Hilburger, 2020; Fig. 1d). Controlled post-buckling is equally exploited in functional design: prestrained elastomers buckle semiconductor ribbons into stretchable layouts and patterned 3D architectures (Sun et al., 2006; Su et al., 2012; Xu et al., 2015), while stiff films on compliant substrates form tunable surface wrinkles (Cai et al., 2011; Fig. 1c). Whether buckling is avoided to ensure safety or exploited to program geometry, predicting the nonlinear response beyond onset is essential.

Layered van der Waals (vdW) crystals extend post-buckling mechanics into a regime of extreme stiffness anisotropy and interlayer coupling. Because their interlayer shear stiffness is orders of magnitude lower than their in-plane stiffness (Liu et al., 2011), these layered crystals can buckle even without the geometric slenderness required of a conventional column (Ren et al., 2016). Under compression or bending, interlayer slip couples directly with layer bending to produce thickness-dependent instabilities ranging from collective rippling to sharp kink localization, spanning the bulk limit down to a few discrete layers (Pan et al., 2019; He et al., 2025; Liu et al., 2025a, 2026). Experimentally, these coupled instabilities manifest as geometrically sharp morphologies such as kink bands in graphite and twin boundaries in bent multilayer hexagonal boron nitride (Liu et al., 2010; Rooney et al., 2018; Figs. 1e,f). Because these morphologies arise from competition among intralayer stretching, layer bending, and nonlinear interlayer potentials, predicting them requires a displacement representation that resolves both distributed global waves and sharply localized bends.

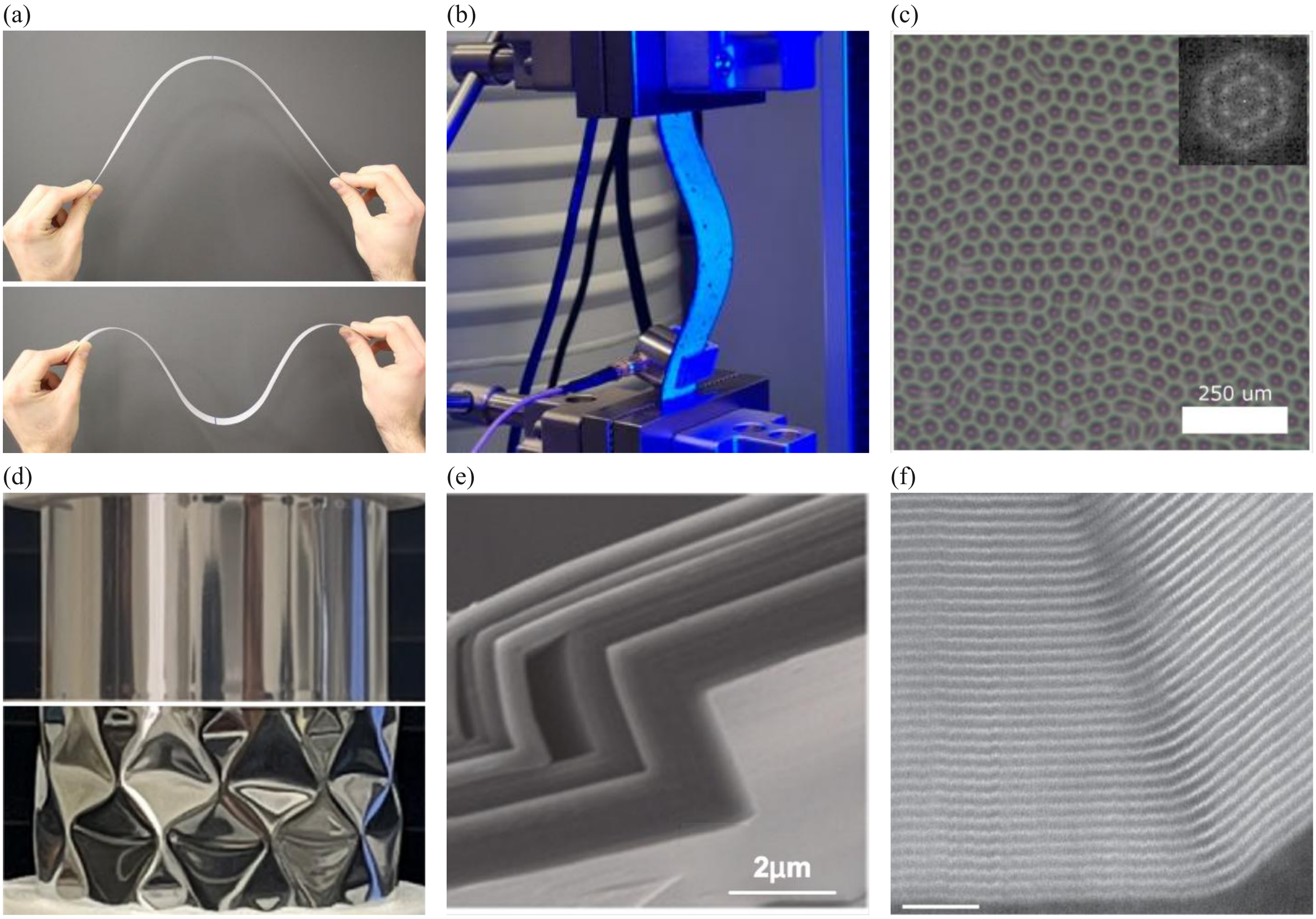

**Fig. 1.** Representative buckling and bending phenomena: (a) two stable shapes of an end-shortened elastic strip (Gomez et al., 2017, Fig. 1a); (b) a carbon-fiber laminate buckled under uniaxial compression (cropped from Wysmulski, 2025, Fig. 6a, CC BY 4.0); (c) surface wrinkling of a stiff film on a compliant substrate (Cai et al., 2011); (d) a Mylar cylinder before and after axial buckling (Lu et al., 2025); (e) kink bands in graphite (Liu et al., 2010, reproduced in Liu et al., 2026); and (f) a twin boundary in bent multilayer hexagonal boron nitride (cropped from Rooney et al., 2018, Fig. 2b, CC BY 4.0; scale bar, 2 nm).

Computing a nonlinear post-buckling path is more demanding than solving a standard elasticity problem because it requires branch selection alongside field approximation. In a symmetric structure, the unbuckled configuration remains a valid equilibrium past the critical load even after losing stability (Timoshenko and Gere, 1961; Hutchinson and Thompson, 2018), so equilibrium equations alone do not select the bifurcated state over the trivial one. Numerical solvers must therefore depart from the trivial branch, separate competing modes, and follow the selected path through limit points or localized folds. In computational mechanics, the finite-element method (FEM) handles this through arc-length continuation (Riks, 1979; Crisfield, 1981), eigenvalue-assisted branch switching (Luo et al., 2016), and viscous or artificial stabilization for unstable transitions (Dassault Systèmes, 2025). Related numerical frameworks include isogeometric analysis for exact spline geometries (Hughes et al., 2005), Koiter-type reduced-order expansions near bifurcation (Luo et al., 2016; Leonetti et al., 2018), and classical Ritz or Galerkin approximations using trigonometric trial functions for idealized geometries (Walker, 1969). In practice, however, their accuracy depends closely on mesh resolution or trial-basis choice, the form and amplitude of prescribed imperfections, and continuation controls. This sensitivity is especially pronounced in cylindrical shells, where the prescribed reference imperfection directly modifies the predicted collapse load (Hutchinson and Thompson, 2018; Hilburger, 2020), and in layered vdW solids, where nonlinear interlayer potentials require specialized discrete-layer kinematics to capture slip-driven kink localization

(Han et al., 2020; Huang et al., 2023; Liu et al., 2026).

Physics-informed neural networks (PINNs) offer a mesh-free alternative, parameterizing continuum fields with differentiable networks trained on governing residuals or variational energies (Raissi et al., 2019), and have recently been applied to predict critical loads in axially compressed shells (Liu et al., 2024). Extending standard residual-based multilayer perceptrons (MLPs) to nonlinear post-buckling faces two fundamental obstacles. First, coordinate-based MLPs suffer from spectral bias toward low-frequency functions (Rahaman et al., 2019; Wang et al., 2022, 2025), hindering accurate resolution of higher-order waves and localized curvature. Second, in a conservative structure, the strong-form equilibrium residual vanishes on both stable and unstable branches (Timoshenko and Gere, 1961), providing no energetic preference for stable post-buckled equilibria. Minimizing the total potential energy directly addresses this second obstacle (Samaniego et al., 2020; Nguyen-Thanh et al., 2020) because stable equilibrium configurations correspond to local energy minima, provided a small perturbation or continuation step initiates departure from a symmetric trivial state. Paired with analytical distance functions for exact boundary enforcement (Sukumar and Srivastava, 2022), such variational neural solvers behave markedly differently from strong-form residuals (Li et al., 2021) and have been applied to plate buckling and nonlinear bending (Zhuang et al., 2021; Huang and Peng, 2024), curved shells (Bastek and Kochmann, 2023), Onsager dissipative evolution (Huang et al., 2022), and creep buckling (Lin et al., 2026). Even within an energy formulation, however, spectral bias persists: accuracy still hinges on whether the trial network can adapt its spatial scales as smooth modes sharpen into high-order waves or localized folds.

Kolmogorov–Arnold networks (KANs) depart from standard MLPs by placing learnable univariate functions on network edges rather than fixed activations at nodes, motivated by the Kolmogorov–Arnold representation theorem (Liu et al., 2025b). Recent physics-informed studies (Toscano et al., 2025) have explored energy-based KAN solvers (Wang et al., 2025), Chebyshev polynomial formulations (Guo et al., 2025), and separable architectures that reduce multidimensional evaluation cost (SPIKANs; Jacob et al., 2025; extending the separable PINNs of Cho et al., 2023), alongside controlled benchmarks against MLPs (Shukla et al., 2024). Within structural mechanics, KANs have been paired with finite elements for curved and stiffened shells (Huang et al., 2025) and with spectral differential quadrature to predict linear mechanical and thermal buckling thresholds of sandwich plates (Hoang et al., 2026; Hoang and Thanh, 2026). Because classical buckling modes are inherently oscillatory, trigonometric bases are a natural choice over purely polynomial or spline expansions. Whereas coordinate-based MLPs mitigate spectral bias through periodic activations or Fourier feature mappings (Sitzmann et al., 2020; Tancik et al., 2020; Wang et al., 2021), SineKAN embeds trainable sine terms directly within each univariate KAN edge function (Reinhardt et al., 2025). Yet existing KAN studies in structural stability have focused largely on linear critical thresholds or static deformation, leaving open whether trainable sinusoidal edge functions can reliably follow nonlinear post-buckling paths as smooth global waves evolve into higher-order oscillations, localized curvature, snap-back, or kink bands (Hutchinson and Thompson, 2018; Liu et al., 2026).

Here we develop Buckling-PIKAN, an energy-based physics-informed Kolmogorov–Arnold network that combines trainable sinusoidal edge functions with hard kinematic boundary constraints and incremental continuation for nonlinear post-buckling. After benchmarking the method on Euler–Bernoulli beams, we apply the same sinusoidal formulation to compressed square plates, wrinkling supported films, imperfect cylindrical shells, and layered van der Waals solids, from smooth bifurcations to snap-back and kink localization. Section 2 presents the variational formulation, displacement representations, and incremental solver. Section 3 benchmarks four network architectures on first- and higher-order Euler-beam branches, and Section 4 applies Buckling-PIKAN to plates, films, shells, and layered crystals. Section 5 discusses the broader mechanical and computational implications alongside current limitations, and Section 6 summarizes the main conclusions.

## 2. The Buckling-PIKAN framework

While the critical load and linear buckling mode identify the onset of instability, further loading drives finite amplitudes and pronounced changes in spatial scale. Because multiple equilibrium configurations can coexist at the same imposed shortening, tracing a post-buckling response requires finding a kinematically admissible displacement field $\boldsymbol{q}$ at successive load stations along a chosen equilibrium branch. For conservative slender structures, equilibrium states are stationary points of the total potential energy, and stable post-buckled configurations correspond to local energy minima. Although the specific energy terms differ across beams, plates, films, shells, and layered solids, setting the network training loss directly equal to the total potential energy unifies post-buckling analysis across geometries by aligning parameter optimization with physical energy minimization. Figure 2 outlines the resulting Buckling-PIKAN architecture and workflow across five structural classes: Section 2.1 formulates the total potential energy functional, Section 2.2 defines the sinusoidal KAN and baseline displacement representations, and Section 2.3 describes how raw network outputs are mapped onto kinematically admissible fields and optimized incrementally along the post-buckling path.

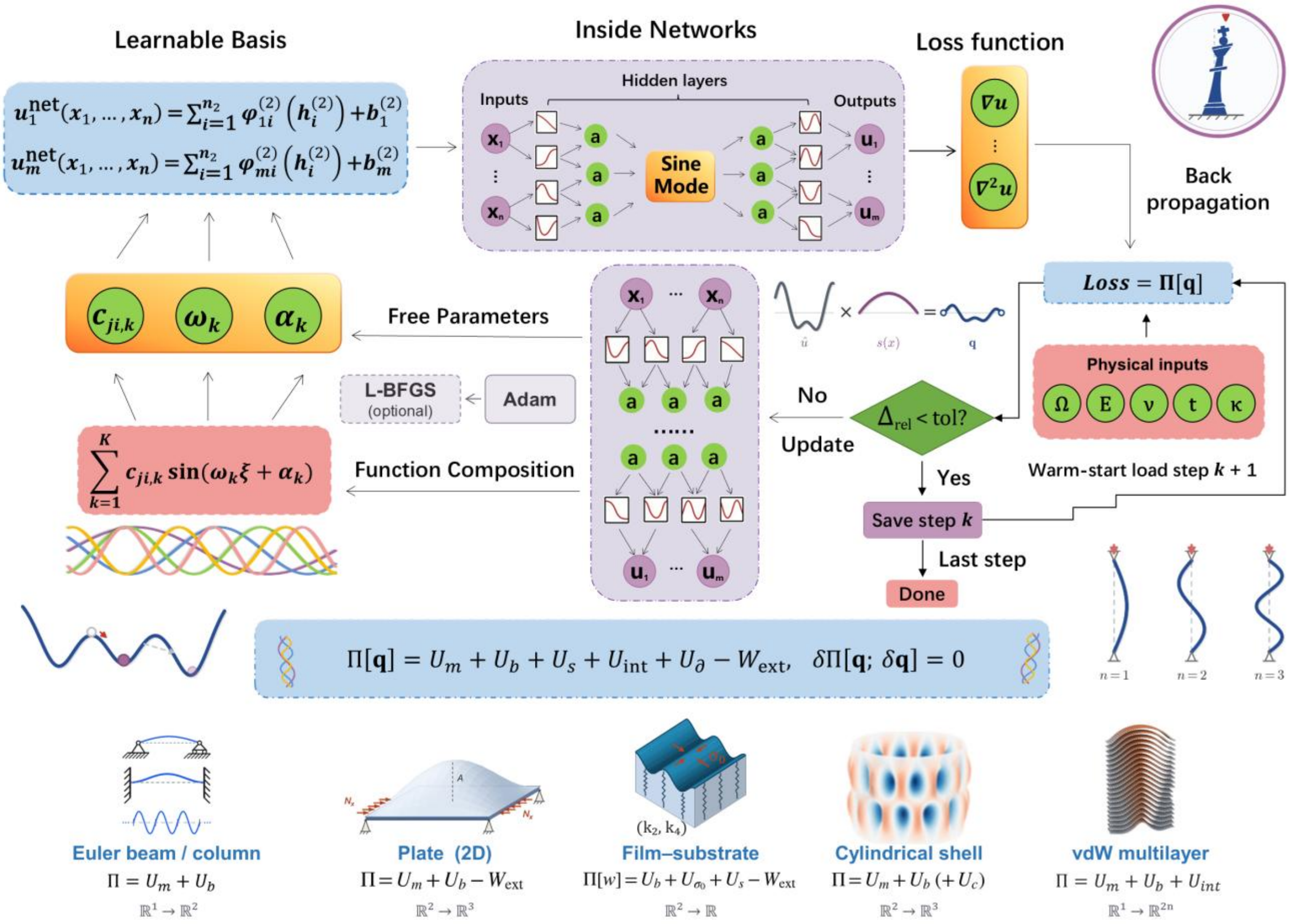

**Fig. 2.** Overview of the Buckling-PIKAN framework. Trainable sinusoidal edge functions (with effective amplitudes parameterized as in Section 2.2) map spatial coordinates to raw network outputs, hard boundary maps enforce kinematic admissibility, and total potential energy minimization updates the network parameters across the five structural classes illustrated in the lower row (the axisymmetric short shell reduces to one axial input and two displacements). Sequential loading paths use the warm-started incremental loop shown, whereas the periodic film is solved independently at each prescribed stress level. Prestress and transverse-pressure terms apply to the supported film, and the end-normal penalty applies to the non-axisymmetric cylindrical shell.

## 2.1 Variational energy formulation

Elastic buckling is governed by competition among stored deformation energies (Timoshenko and Gere, 1961; Thompson and Hunt, 1973). Under compression, transverse deflection relieves in-plane stretching at the expense of bending curvature, while compliant substrates, interlayer interactions, or elastic end restraints add further energy contributions depending on the system. Consequently, deformation modes with different wavelengths and amplitudes carry distinct total potential energies at the same imposed end-shortening. For the conservative structural models considered here, the total potential energy functional takes the general form

$$\Pi[\boldsymbol{q}] = U[\boldsymbol{q}] - W_{\text{ext}}[\boldsymbol{q}] \tag{1}$$

where the internal potential energy collects the active deformation and interaction contributions,

$$U = U_m + U_b + U_s + U_{\text{int}} + U_\partial \tag{2}$$

where $U_m$ and $U_b$ are the stretching and bending energies, $U_s$ is the substrate energy, and $U_{\text{int}}$ is the interlayer interaction energy. The term $U_\partial$ penalizes elastic boundary restraints and $W_{\text{ext}}$ is the external work. Each case in Sections 3 and 4 retains only its active terms.

Given the potential energy functional in Eqs. (1)–(2), equilibrium at a prescribed load or shortening is governed by the principle of virtual work. When compression is applied through a prescribed end-shortening, all kinematically admissible displacement fields satisfy that end constraint, so the corresponding end reactions perform no work on admissible virtual displacements and equilibrium requires

$$\delta \Pi[\boldsymbol{q}; \delta \boldsymbol{q}] = \delta U[\boldsymbol{q}; \delta \boldsymbol{q}] - \delta W_{\text{ext}}[\boldsymbol{q}; \delta \boldsymbol{q}] = 0 \tag{3}$$

for every virtual displacement $\delta \boldsymbol{q}$ satisfying the homogeneous form of the prescribed kinematic constraints. Because this stationarity condition holds on both stable and unstable equilibrium branches (Timoshenko and Gere, 1961; Thompson and Hunt, 1973; Hutchinson and Thompson, 2018), minimizing the total potential energy directly provides a variational criterion that favors lower-energy stable states while probing all variations accessible through the parameterized trial field.

## 2.2 Network representations of displacement fields

Minimizing the potential energy in Section 2.1 requires a differentiable trial field capable of resolving both smooth global buckling waves and sharply localized post-buckled curvature. Near onset, the critical buckling mode usually sets a single dominant length scale, such as the half-wave of a simply supported beam or the critical wrinkle period of a supported film (Timoshenko and Gere, 1961; Cai et al., 2011; Zhu, 2025). Under further compression, however, curvature can concentrate locally while the structure retains its global deflected shape (Ren et al., 2016; Liu et al., 2026). To capture these coexisting spatial scales within a compact network, Buckling-PIKAN builds on Kolmogorov–Arnold networks (Liu et al., 2025b) and sinusoidal edge expansions (Reinhardt et al., 2025) by placing trainable sinusoidal functions directly on each network edge.

Whereas a conventional multilayer perceptron (MLP, Fig. 3a) multiplies incoming states $h_1, \ldots, h_i$ by scalar weights $W_{j1}, \ldots, W_{ji}$, sums them with a bias $b_j$ at receiving unit $j$, and applies a fixed SiLU activation to obtain $h_j$ across hidden layers $h^{(1)}$ and $h^{(2)}$, a KAN transforms each edge input through a learnable univariate function (shown as boxes in Fig. 3b) and sums the incoming contributions at each node. In the representative two-hidden-layer architecture of Fig. 3(b), the inputs $x_1, \ldots, x_{n_{\text{in}}}$ represent spatial coordinates or geometry-matched coordinate features, and the outputs $y_1, \ldots, y_{n_{\text{out}}}$ provide the raw network outputs entering the kinematic boundary maps (Section 2.3). Three columns of edge-function boxes $\varphi^{(0)}$, $\varphi^{(1)}$, and $\varphi^{(2)}$ map nodes indexed by $i$ to node $j$ through the hidden-layer summation nodes $h_i^{(1)}$ and $h_i^{(2)}$, marked by white circles with a “+” symbol, while one to three hidden layers are used across the structural models in Tables A.1 and B.1.

Specifically, following an edge in Fig. 3(b) from input $x_i$ to node $j$ in the first column of white “+” nodes evaluates the edge value $\varphi_{ji}^{(0)}(x_i)$. At each hidden node, the “+” symbol denotes summation of the incoming edge values, after which node $j$ adds its trainable bias, $b_j^{(0)}$ in the first hidden layer or $b_j^{(1)}$ in the second, and applies $\tanh$ to obtain the value passed to the next layer,

$$h_j^{(1)} = \tanh\left[\sum_{i=1}^{n_{\text{in}}} \varphi_{ji}^{(0)}(x_i) + b_j^{(0)}\right] \tag{4a}$$

where $n_{\text{in}}$ is the number of inputs and $b_j^{(0)}$ is the trainable bias of the receiving node. The second hidden layer applies the same operation to the first-layer states, yielding $h_j^{(2)}$. The tanh activation confines each hidden output to $(-1,1)$, so each sine term in the next layer samples a bounded range of phases for a given frequency. Finally, each output node sums the edge values received from the second hidden layer and adds its bias to yield

$$y_j = \sum_{i=1}^{n_2} \varphi_{ji}^{(2)}(h_i^{(2)}) + b_j^{(2)} \tag{4b}$$

where $n_2$ is the width of the second hidden layer. Within each layer of Eqs. (4a)–(4b), suppressing the layer index for brevity, the trainable sine basis functions and the univariate edge function connecting node $i$ to node $j$ are defined as

$$s_k(\xi) = \sin(\omega_k \xi + \alpha_k), k = 1, \ldots, K \tag{5a}$$

$$\varphi_{ji}(\xi) = \sum_{k=1}^{K} c_{ji,k}\, s_k(\xi) + a_{ji}\mathrm{SiLU}(\xi) \tag{5b}$$

where $\xi$ is the scalar input to the edge and $K$ is the prescribed number of sine terms. The angular frequencies $\omega_k$ and phases $\alpha_k$ are learned and shared across the edges of the layer. Rather than optimizing $c_{ji,k}$ directly, we parameterize each sine amplitude as $c_{ji,k} = \tilde{c}_{ji,k}(1 + |\omega_k|)^{-1/2}$, where $\tilde{c}_{ji,k}$ is the underlying trainable weight (initialized with a frequency-independent variance, Appendix B.2). Because differentiating $\sin(\omega_k \xi + \alpha_k)$ twice with respect to $\xi$ scales a single edge term by $\omega_k^2$, unscaled high-frequency components can dominate the initial bending energy and its gradients before the global buckling wave forms. The damping factor $(1 + |\omega_k|)^{-1/2}$ leaves low-frequency modes nearly unchanged (approaching unity as $\omega_k \to 0$) while attenuating larger $|\omega_k|$, moderating the single-edge second-derivative scaling at fixed $\tilde{c}_{ji,k}$ from $O(|\omega_k|^2)$ to $O(|\omega_k|^{3/2})$. The SiLU carrier function, $\mathrm{SiLU}(\xi) = \xi/[1 + \exp(-\xi)]$ (Elfwing et al., 2018; Liu et al., 2025b), provides a smooth, nonperiodic trend whose amplitude is governed by the trainable edge weight $a_{ji}$.

The sinusoidal edge form in Eqs. (5) is tailored to the evolving spatial scales of post-buckling deformation. When a slender structure buckles into a low-order global wave and subsequently develops a local fold or bend under further compression, merely scaling the initial buckling mode cannot capture the resulting redistribution of curvature. In Eqs. (5), each sine term carries a trainable wavenumber $\omega_k$ that sets its oscillation period in the edge input $\xi$, a phase shift $\alpha_k$ that positions its peaks and nodes, and an amplitude $c_{ji,k}$, allowing a single edge to superpose broad trends and finer oscillations within one function. For the highlighted red output edge in the Fig. 3(b) inset, the upper plot decomposes the summed edge function (solid red) $\varphi(\xi)$ into its individual weighted sine terms $c_{ji,k}s_k(\xi)$ in solid gray and the smooth SiLU carrier $a_{ji}\mathrm{SiLU}(\xi)$ in dashed gray. In the three lower panels, retaining $K = 1$, 3, and 5 sine terms progressively builds finer local features onto the broad profile, with each shaded band marking the signed increment over the dashed curve from the preceding stage, namely the SiLU carrier for $K = 1$, the one-term sum for $K = 3$, and the three-term sum for $K = 5$.

While Eq. (5b) combines multiple spatial scales by summing sine terms on a single edge, composing edge functions across hidden layers provides a second route to multi-frequency spatial waveforms: the output of one layer modulates the phase of the sine terms in the next. Figure 3(c) illustrates this nesting mechanism through a simplified scalar composition of sine functions,

$$g_{r+1}(\theta) = \sin(\beta g_r(\theta)) \tag{6}$$

with $g_1(\theta) = \sin\theta$, where $\theta$ is the initial phase, $g_r$ is the response after $r$ mappings and $\beta$ is the phase-modulation amplitude. In the upper row of Fig. 3(c), the initial sine mapping $\varphi^{(0)}$ and three $\beta = 5$ compositions $\varphi^{(1)}$ through $\varphi^{(3)}$ generate $g_1$ to $g_4$. The lower panels plot these four responses against $\theta/\pi$, showing progressively finer oscillations over the same input interval. Expanding the second mapping via the classical Jacobi–Anger identity (Abramowitz and Stegun, 1964) gives

$$g_2(\theta) = 2[J_1(\beta)\sin\theta + J_3(\beta)\sin(3\theta) + J_5(\beta)\sin(5\theta) + \cdots] \tag{7}$$

where $J_n$ is the Bessel function of the first kind of order $n$. In this scalar example, sine composition generates third, fifth and higher odd harmonics from a single fundamental frequency, with relative amplitudes governed by $\beta$. In the full sinusoidal KAN layer of Eq. (4a), combining multiple edges with the nonperiodic SiLU carrier, node biases, and trainable phases generates both even and odd harmonics as well as sum and difference frequencies. Within-edge superposition and inter-layer phase composition therefore work together to represent both broad global waves and sharp localized bends, such as the kink transitions examined later in multilayer van der Waals stacks (Section 4.4.2).

To benchmark this sinusoidal representation against conventional node activations and alternative univariate bases in Section 3, we also formulate a standard SiLU-MLP (Fig. 3a) alongside B-spline and Chebyshev KANs (Fig. 3b, lower panels). In those lower panels, each column displays representative weighted basis terms above the summed edge function $\varphi(\xi)$ in red and its linear or SiLU carrier trend in dashed gray. In the baseline MLP, each hidden layer applies a fixed SiLU activation (Elfwing et al., 2018) to an affine map, followed by a linear output layer:

$$\boldsymbol{h}^{(\ell+1)} = \mathrm{SiLU}\left(\boldsymbol{W}^{(\ell)}\boldsymbol{h}^{(\ell)} + \boldsymbol{b}^{(\ell)}\right) \tag{8}$$

where $\mathrm{SiLU}(\cdot)$ is applied elementwise as defined after Eq. (5b). All three KAN models follow the edge-summation layer structure of Eqs. (4), differing only in their univariate edge functions and interlayer mapping. Specifically, B-spline KAN and Chebyshev KAN pass the summed edge values directly to the next layer without the interlayer tanh activation used in the sinusoidal KAN, using the edge expansions

$$\varphi_{ji}^{\mathrm{B}}(s) = a_{ji}^{\mathrm{B}} s + \sum_{r=1}^{G+p} c_{jir}^{\mathrm{B}} B_{r,p}(s) \tag{9a}$$

$$\varphi_{ji}^{\mathrm{C}}(s) = a_{ji}^{\mathrm{C}} s + \sum_{r=0}^{K_{\mathrm{C}}} c_{jir}^{\mathrm{C}} T_r(s) \tag{9b}$$

where $s$ denotes the scalar edge input (plotted as $\xi$ in Fig. 3b), $G$ is the number of spline grid intervals, $p$ is the spline degree and $K_{\mathrm{C}}$ is the maximum Chebyshev degree. Cubic B-splines (de Boor, 2001) are used throughout (Appendix A.1 and Table A.1). Denoting the spline knots by $\xi_r$, letting $B_{r,0}(s)$ be the indicator of $[\xi_r, \xi_{r+1})$, and setting $T_0(s) = 1$ and $T_1(s) = s$, the B-spline basis and Chebyshev polynomials (Mason and Handscomb, 2003) satisfy

$$B_{r,p}(s) = \frac{s-\xi_r}{\xi_{r+p}-\xi_r} B_{r,p-1}(s) + \frac{\xi_{r+p+1}-s}{\xi_{r+p+1}-\xi_{r+1}} B_{r+1,p-1}(s) \tag{10a}$$

$$T_{r+1}(s) = 2sT_r(s) - T_{r-1}(s) \tag{10b}$$

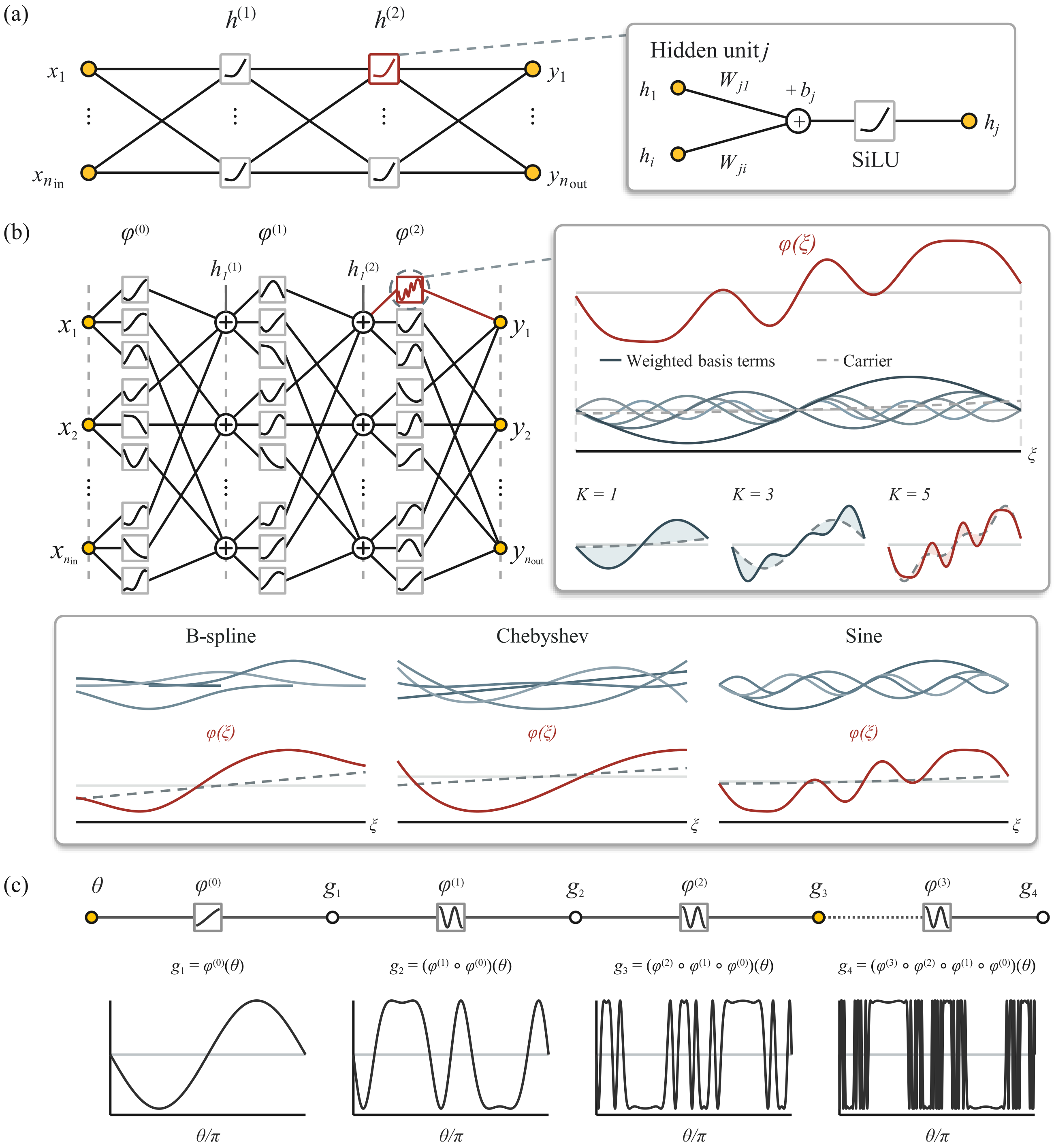

**Fig. 3.** Network representations of the displacement field. (a) MLP with the SiLU hidden-node update of Eq. (8). (b) Two-hidden-layer sinusoidal KAN mapping spatial inputs through learnable univariate edge functions and interlayer tanh hidden nodes to raw displacement outputs. The enlarged inset decomposes one output edge function into its SiLU carrier and weighted sine terms, showing cumulative superposition for $K = 1$, $3$, and $5$. The plots below the network show the weighted B-spline, Chebyshev, and sine terms and their resulting edge functions (B-spline and Chebyshev KANs omit the interlayer tanh activation). (c) Successive compositions $g_1$ through $g_4$ of a scalar sine mapping with phase-modulation amplitude $\beta = 5$, illustrating how layer nesting generates higher harmonics.

## 2.3 Kinematic constraints and incremental optimization

Coupling the variational objective of Section 2.1 with the sinusoidal KAN representation of Section 2.2 completes the Buckling-PIKAN solution loop in Fig. 2. Before evaluating strains and curvatures, the raw outputs $u_j^{\text{net}}$ (written $y_j$ in Section 2.2) are transformed into kinematically admissible displacement fields. For each component $q_j$ subject to a homogeneous Dirichlet condition, a distance-function hard constraint (Sukumar and Srivastava, 2022) writes

$$q_j(x) = s_j(x)u_j^{\mathrm{net}}(x) \tag{11}$$

where $s_j(x)$ vanishes on the constrained boundary so that the essential boundary condition holds identically. Nonhomogeneous prescribed displacements add a known lifting field matching the boundary values (as in Eq. (12b)), whereas periodic domains encode spatial coordinates through trigonometric inputs and subtract a reference-point value where needed to fix rigid-body translation. Substituting the resulting admissible vector field $\boldsymbol{q}$ into Eqs. (1)–(2) yields the total potential energy $\Pi[\boldsymbol{q}]$, which serves directly as the training loss, supplemented only where necessary by case-specific initialization, branch-retention, or amplitude-control terms to stay on a selected branch (Appendices A and B).

At each prescribed load or shortening station, automatic differentiation backpropagates the energy gradient through the admissible trial field to update the trainable network parameters $\boldsymbol{\Theta}$ (weights, frequencies, phases, and biases) using case-specific schedules of Adam (Kingma and Ba, 2015) and L-BFGS (Liu and Nocedal, 1989). For the long shell, Adam initializes only the first standard station. Subsequent stations and the amplitude-controlled segment use L-BFGS alone (Supplementary Note 4). Once the step stopping criterion is met (a relative iteration change $\Delta_{\mathrm{rel}} < \mathrm{tol}$ or the iteration limit), the optimized state is recorded and its parameters warm-start the next load increment. Starting from a small symmetry-breaking perturbation or modal condition, this loop traces the post-buckling path sequentially, whereas the periodic film–substrate problem (Section 4.2) is solved separately at each stress level.

Across the case studies in Sections 3 and 4, this variational workflow is implemented through three geometry-matched trial-field forms: (i) direct one-dimensional networks for nonperiodic Euler beams, axisymmetric shells, and finite vdW stacks, whose spatial derivatives are obtained by automatic differentiation, (ii) a separable product of two one-dimensional sinusoidal KANs for square plates, with analytical branch derivatives and tensor-product Gauss quadrature (Cho et al., 2023; Jacob et al., 2025), and (iii) networks with periodic or harmonic coordinate features. Within this third class, periodic Euler beams and periodic vdW solids differentiate automatically, supported films evaluate spatial derivatives by Fourier differentiation on a periodic grid, and non-axisymmetric cylindrical shells apply discrete surface-element operators on a structured mesh. All three forms share the sinusoidal KAN architecture of Section 2.2 and minimize Eqs. (1)–(2). Section 3 first benchmarks this sinusoidal representation against alternative bases and boundary factors on Euler–Bernoulli beams.

## 3. The Euler beam benchmark

This section benchmarks the sinusoidal basis used in Buckling-PIKAN (denoted Sine KAN below for direct parity with the alternative bases) against B-spline KAN, Chebyshev KAN, and a standard multilayer perceptron (MLP) on the buckling and post-buckling of Euler–Bernoulli beams under simply supported, clamped, and periodic boundary conditions. We evaluate first-mode onset, multi-seed robustness, deep post-buckling, and higher-order spectral accuracy (Sections 3.1–3.3).

### 3.1 Problem setup and comparison framework

Euler–Bernoulli beams provide an ideal controlled benchmark because their exact linear critical loads, analytical buckling modes, and distinct boundary classes allow the effects of network basis choice and hard boundary constraints to be isolated cleanly before addressing two- and three-dimensional structures. As shown in Supplementary Fig. S1, we consider a rectangular beam of length $L = 50\,\mathrm{nm}$, width $b = 1\,\mathrm{nm}$, thickness $h = 0.5\,\mathrm{nm}$, and Young’s modulus $E = 1000\,\mathrm{nN\,nm^{-2}}$. The imposed end-shortening $\Delta = \varepsilon L$ defines the nominal compressive strain $\varepsilon \geq 0$. Within the variational formulation of Section 2, the transverse displacement $w(x)$ and axial displacement $u(x)$ satisfy essential boundary conditions identically via

$$w(x) = s_w(x)\mathrm{net}_w(x) \tag{12a}$$

$$u(x) = -\varepsilon x + s_u(x)\mathrm{net}_u(x) \tag{12b}$$

where $\mathrm{net}_w$ and $\mathrm{net}_u$ denote the two raw network outputs. For simply supported ends, $s_w = s_u = x(L-x)/L^2$, enforcing zero end deflections identically while allowing the zero-moment condition to arise naturally from energy stationarity without penalty terms, whereas clamped ends retain the same axial factor and set $s_w = x^2(L-x)^2/L^4$ to enforce zero end slope as well.

For a prescribed initial profile $w_0(x)$, the total potential energy follows classical nonlinear beam theory (Timoshenko and Gere, 1961),

$$\Pi[u,w] = \int_0^L \left[\frac{EA}{2}\varepsilon_{\mathrm{m}}^2 + \frac{EI}{2}w_{,xx}^2\right]\mathrm{d}x \tag{13a}$$

where $A = bh$ and $I = bh^3/12$. $\varepsilon_{\mathrm{m}}$ represents the von Kármán membrane strain,

$$\varepsilon_{\mathrm{m}} = u_{,x} + \frac{1}{2}w_{,x}^2 + w_{0,x}w_{,x} \tag{13b}$$

The boundary maps in Eqs. (12a)–(12b) identically satisfy the prescribed axial end displacements $u(0) = 0$ and $u(L) = -\Delta$ together with the essential parts of the transverse boundary conditions. For simply supported ends,

$$w(0) = w(L) = 0 \tag{14a}$$

$$w_{,xx}(0) = w_{,xx}(L) = 0 \tag{14b}$$

and for clamped ends,

$$w(0) = w(L) = 0 \tag{14c}$$

$$w_{,x}(0) = w_{,x}(L) = 0 \tag{14d}$$

For periodic ends, periodicity is instead built directly into the network inputs (as detailed below), writing $u(x) = -\varepsilon x + \tilde{u}(x)$, with periodic displacement fluctuations (Appendix A),

$$\tilde{u}(0) = \tilde{u}(L) \tag{15a}$$

$$w(0) = w(L) \tag{15b}$$

$$w_{,x}(0) = w_{,x}(L) \tag{15c}$$

For each selected branch index $m$ (denoting the $m$-th simply supported mode, $m$-th symmetric clamped branch, or $m$-th periodic harmonic, Appendix A.2), the linear critical strain and load of the perfect beam define the normalized coordinates,

$$t = \varepsilon/\varepsilon_{\mathrm{c}}^{(m)} \tag{16a}$$

$$\overline{P} = P/P_{\mathrm{c}}^{(m)} \tag{16b}$$

We compare the four architectures of Section 2.2 on the same beam energy in Eq. (13a): Sine KAN (Eqs. 4a–5b), B-spline KAN and Chebyshev KAN (Eqs. 9a–10b), and the standard SiLU-MLP (Eq. 8, Fig. 3a,b, and Supplementary Fig. S2).

For nonperiodic beams, all four networks map the normalized axial coordinate to two raw outputs ($\mathrm{net}_u$ and $\text{net}_w$) that enter Eqs. (12). Because these analytical boundary factors carry no trainable weights, all approximation capacity resides in the networks themselves. For periodic beams, all four architectures instead share the harmonic coordinate pair $\left(\cos\left(\frac{2m\pi x}{L}\right), \sin\left(\frac{2m\pi x}{L}\right)\right)$, enforcing periodicity and the target branch wavelength identically across models. Layer widths and basis degrees are chosen using one hidden layer for each KAN and two hidden layers for the MLP so that trainable parameter counts stay closely matched: 311–342 parameters for nonperiodic beams and 298–452 for periodic beams (Table A.1). All four models share matched loading schedules, symmetry-breaking perturbations, and optimization budgets.

Post-buckling paths follow the incremental continuation and automatic-differentiation loop of Section 2.3 on Eq. (13a) using Adam, with L-BFGS refinement at selected first-mode stages, while higher-order runs additionally impose a mode-matched initial imperfection $w_0(x)$ with coefficient $A_0 = 0.001\,\text{nm}$ and use lower-mode projection constraints on nonperiodic branches (Appendix A.3) to remain on the target mode. Each first-mode case is repeated across 15 independent seeds per boundary condition (45 runs per architecture) to measure initialization sensitivity. Computed axial reactions, obtained via automatic differentiation as $P = L^{-1}(\partial \Pi / \partial \varepsilon)_{\boldsymbol{\Theta}}$ with the optimized network parameters $\boldsymbol{\Theta}$ of Section 2.3 held fixed, are normalized via Eqs. (16a)–(16b) and benchmarked against finite-element solutions of the same von Kármán model, with full loading schedules, optimizer settings, and error definitions detailed in Appendices A.3 and A.4.

## 3.2 First-mode buckling and post-buckling

We first evaluate first-mode buckling onset across 45 runs per network (Fig. 4 and Table 1), then benchmark post-buckling axial loads against FEM near onset (Table 2 and Supplementary Fig. S3) and up to 1% compression (Supplementary Fig. S4 and Table 3). Among the three KAN bases, Sine KAN identified first-mode buckling onset most reliably across boundary conditions. Across all 45 runs, both Sine KAN and the MLP detected onset at the first sampled strain step beyond the theoretical critical value, corresponding to a uniform 0.625% relative difference set by the discrete strain-grid spacing (Table 1). By contrast, B-spline KAN and Chebyshev KAN exhibited mean onset errors of 8.597% and 17.847%, driven by delayed buckling transitions on simply supported beams (19.583% for B-spline KAN) and periodic beams (52.083% for Chebyshev KAN). Sine KAN also records the shortest mean run time among the three KANs under every boundary condition (Table 1).

**Table 1.** First-mode mean buckling onset strain errors and mean run times for Euler–Bernoulli beams across boundary conditions (15 independent initializations per case, with the onset criterion defined in Appendix A.3).

| Network | Simply supported | | Clamped | | Periodic | |
|---|---|---|---|---|---|---|
| | Onset error (%) | Time (min) | Onset error (%) | Time (min) | Onset error (%) | Time (min) |
| Sine KAN | 0.625 | 27.42 | 0.625 | 22.72 | 0.625 | 31.27 |
| B-spline KAN | 19.583 | 52.21 | 4.917 | 40.71 | 1.292 | 71.20 |
| Chebyshev KAN | 0.833 | 98.70 | 0.625 | 69.90 | 52.083 | 72.91 |
| MLP | 0.625 | 16.35 | 0.625 | 19.02 | 0.625 | 18.40 |

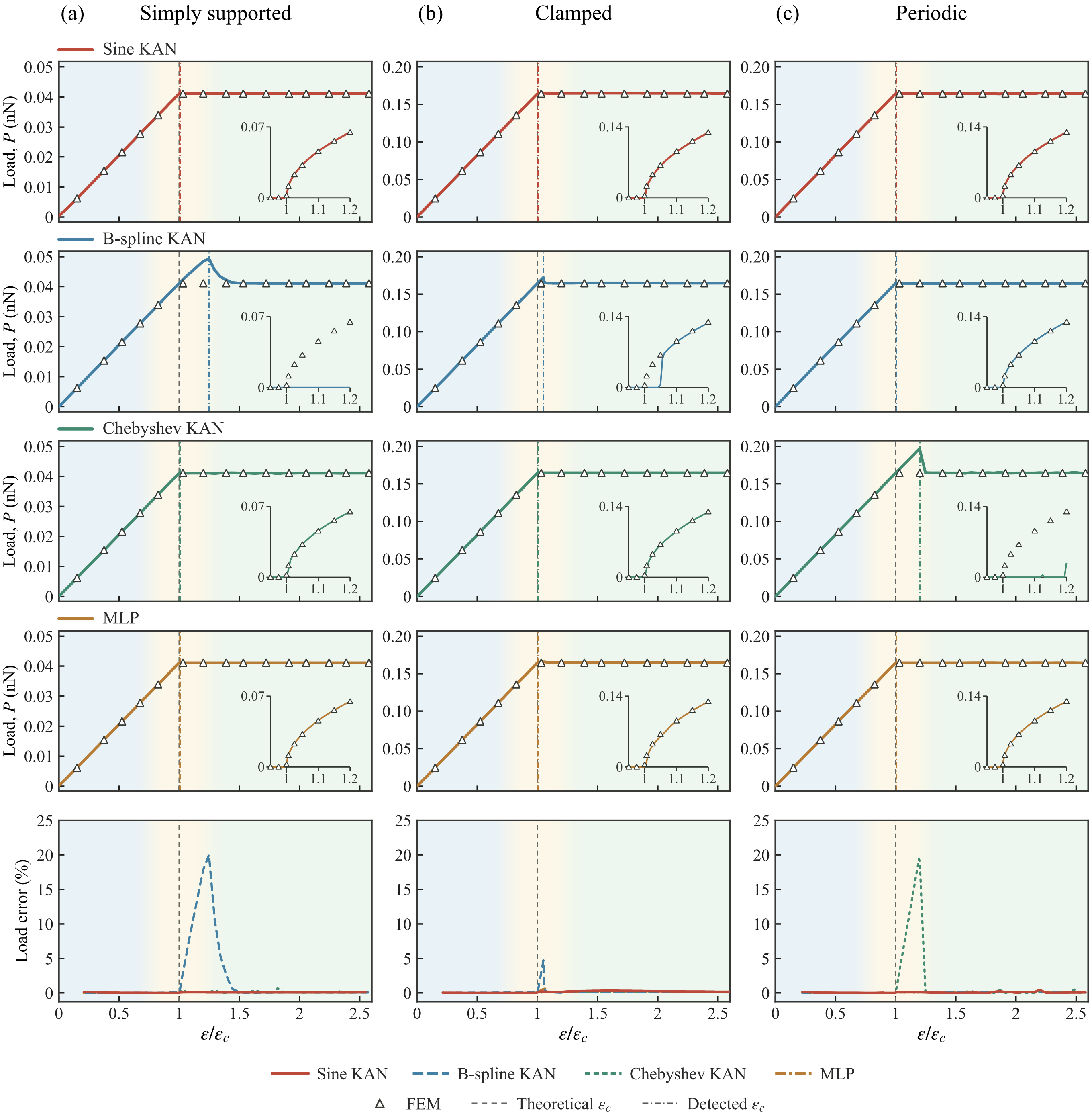

**Fig. 4.** First-mode Euler-beam post-buckling load paths and relative load errors against FEM for (a) simply supported, (b) clamped, and (c) periodic boundary conditions. Insets show half the peak-to-peak deflection (nm) versus normalized strain (equal to half the peak deflection for one-sided nonperiodic modes with zero baseline).

Figure 4 illustrates representative load paths across the first buckling transition. Sine KAN accurately captures the transition from the linear pre-buckling response to the post-buckling plateau for all three boundary conditions, whereas B-spline KAN on the simply supported beam and Chebyshev KAN on the periodic beam depart late from the trivial branch and overshoot the axial load near onset. The 15-seed statistics over $1 \leq t \leq 2.5$ confirm this trend (Table 2, with individual runs in Supplementary Fig. S3). Across all three boundary conditions, the 15-seed mean load errors for Sine KAN and the MLP stay at or below 0.16% and 0.29%, respectively, whereas B-spline KAN averages 4.43% under simple supports and Chebyshev KAN reaches 10.60% under periodic ends.

**Table 2.** First-mode near-onset mean absolute relative load errors over $1 \leq t \leq 2.5$ across boundary conditions (mean ± standard deviation (SD) in %, across 15 independent initializations per case and 60 common loading stations per run).

| Network | Simply supported | Clamped | Periodic |
|---|---|---|---|
| Sine KAN | 0.0934 ± 0.0050 | 0.1517 ± 0.0275 | 0.1088 ± 0.0248 |
| B-spline KAN | 4.4250 ± 1.1577 | 0.3828 ± 0.1282 | 0.1198 ± 0.0542 |
| Chebyshev KAN | 0.1432 ± 0.0566 | 0.1040 ± 0.0080 | 10.5956 ± 6.8769 |
| MLP | 0.0843 ± 0.0071 | 0.2811 ± 0.1011 | 0.0971 ± 0.0018 |

Extending the first-mode continuation to a nominal compressive strain of $0.01$ (Supplementary Fig. S4) tests accuracy deep into the post-buckling regime. In the normalized strain coordinate $t = \varepsilon/\varepsilon_{\mathrm{c}}^{(1)}$ of Eq. (16a), this endpoint corresponds to $t \approx 121.6$ for the simply supported beam and $t \approx 30.4$ for clamped and periodic ends. Table 3 summarizes the mean and maximum absolute relative load errors along this deep post-buckling path. Sine KAN achieves the lowest mean and maximum errors under simple supports (0.08% and 0.21%, versus 0.97% maximum for the MLP), stays within 0.26% maximum under clamped ends (avoiding the 1.94% peak of B-spline KAN), and gives a mean error close to B-spline KAN on this representative periodic path (0.11%, 1.36% maximum), without the 6.96% single-station spike seen in the corresponding MLP run. Supplementary Note 1 derives the analytical first-mode shapes, and Supplementary Figs. S5–S9 provide the corresponding deflection amplitudes, profile errors, and soft-constraint comparisons.

**Table 3.** Mean and maximum absolute relative load errors (%) in deep first-mode post-buckling (one representative run per network across 142 common loading stations over $t \geq 2.5$ up to $\varepsilon = 0.01$).

| Statistic | Boundary condition | Sine KAN | B-spline KAN | Chebyshev KAN | MLP |
|---|---|---|---|---|---|
| Mean | Simply supported | 0.0752 | 0.1007 | 0.1420 | 0.2210 |
| Mean | Clamped | 0.1560 | 0.7306 | 0.0901 | 0.1159 |
| Mean | Periodic | 0.1143 | 0.1095 | 0.3460 | 0.2209 |
| Maximum | Simply supported | 0.2084 | 0.6118 | 1.1564 | 0.9723 |
| Maximum | Clamped | 0.2561 | 1.9375 | 0.2627 | 0.1821 |
| Maximum | Periodic | 1.3602 | 0.7175 | 2.0545 | 6.9562 |

### 3.3 Higher-order buckling branches

Practical post-buckling phenomena such as film wrinkling, shell dimpling, and multilayer kinking involve rapid spatial oscillations well beyond a single smooth half-wave (Cai et al., 2011; Hutchinson and Thompson, 2018; Pan et al., 2019). We next test spectral accuracy on fifth- and eighth-order beam branches, using the symmetric modes under clamped ends, along 140-station loading paths evaluated over the common window $1 \leq t \leq 2.5$ across all three boundary conditions under a stage-wise Adam schedule with near-onset L-BFGS refinement. Load paths are shown in Fig. 5 for $m = 8$ and Supplementary Fig. S10 for $m = 5$, with quantitative error summaries for both modes in Table 4.

On nonperiodic beams, the SiLU MLP substantially overshoots the finite-element load as the response turns onto the post-buckling plateau. Under simple supports, its largest error between $t = 1$ and 1.25 reaches 7.64% for mode 5 (Supplementary Fig. S10) and 15.92% for mode 8 (Fig. 5), occurring at $t = 1.069$ and 1.150, respectively, whereas all three KANs remain within 0.10% of the reference throughout this interval for both modes. Under clamped ends, the MLP similarly overpredicts the load over the same interval by up to 13.61% for mode 5 (at $t = 1.144$) and 4.67% for mode 8 (at $t = 1.131$), with the eighth-mode error rising further to 7.42% at $t = 2.500$. Table 4 summarizes the resulting mean errors up to $t = 2.5$ for this initialization.

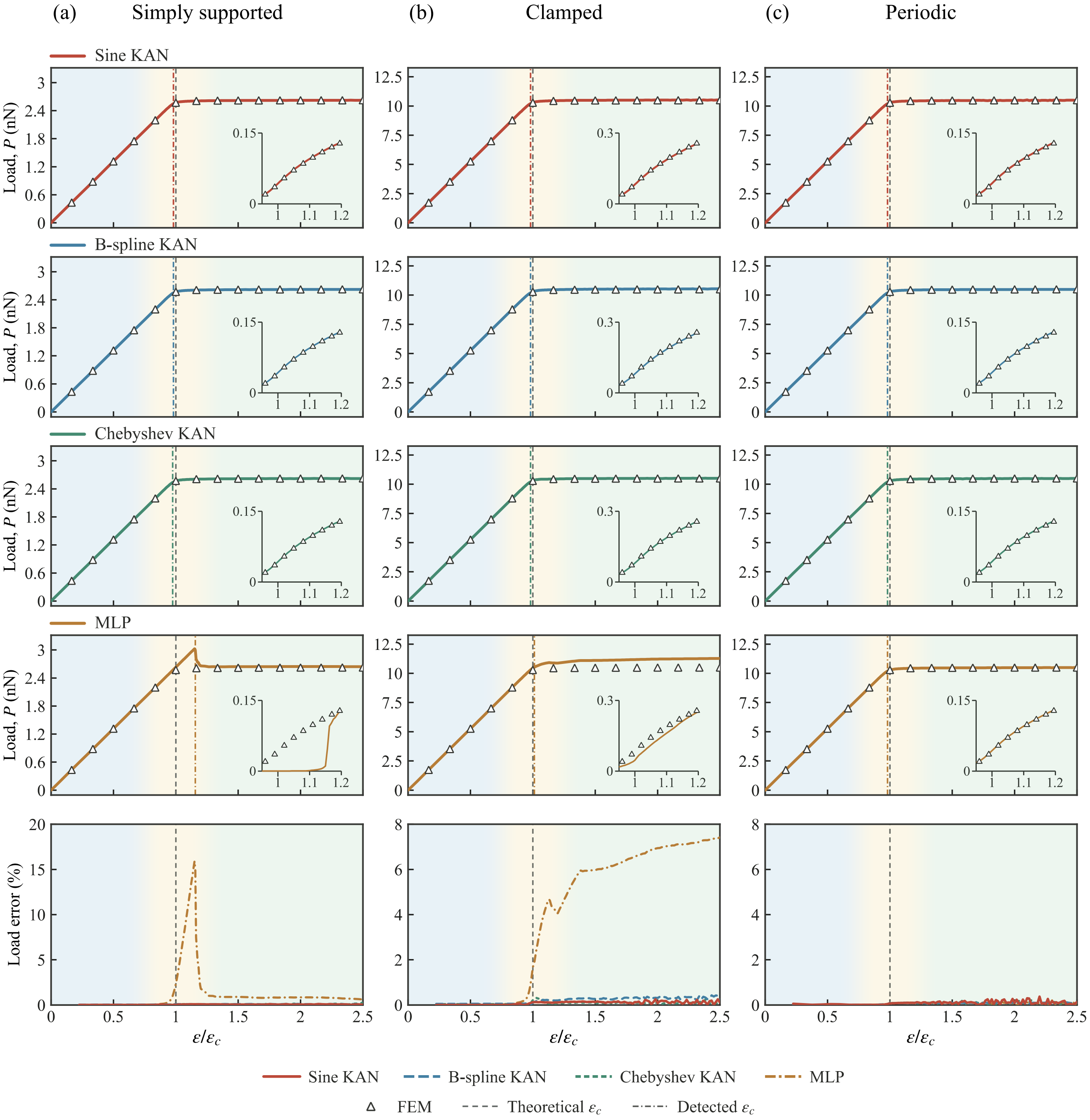

**Fig. 5.** Eighth-order Euler-beam post-buckling load paths and relative load errors against FEM for (a) simply supported, (b) clamped, and (c) periodic boundary conditions. Insets show maximum absolute deflection (nm) versus normalized strain. Vertical dash-dotted lines (“Detected $\varepsilon_c$”) mark the first of three consecutive stations where the reaction drops to or below 99% of an origin-constrained linear fit to up to 20 pre-deflection positive-strain stations, distinct from the deflection-based onset criterion in Table 1.

On periodic beams, differences among all four architectures shrink markedly because the prescribed target-harmonic input directly supplies the required spatial frequency, testing branch continuation rather than frequency discovery. Repeated 15-seed runs for the fifth mode under a 140-station pure-Adam schedule further confirm these nonperiodic rankings while keeping all four periodic means within 0.08%–0.10%. Across all three boundary conditions, Sine KAN averages 0.07%–0.25%, whereas the MLP averages 2.47% under simple supports and 4.15% under clamping, and B-spline KAN averages 1.26% under clamped ends (Supplementary Table S1). Replacing SiLU in the MLP with five alternative activations does not remove the nonperiodic overshoot (Supplementary Figs. S11 and S12): tanh, Softplus, sigmoid, and an unscaled sine activation still overshoot the eighth-mode load by 22.4%–124.7%, and even the best MLP variant (GELU, peaking at 0.84% simply supported and 2.38% clamped over $1 \leq t \leq 2.5$) remains less accurate than all three KANs.

**Table 4.** Mean absolute relative load errors (%) for higher-order Euler-beam branches over $1 \leq t \leq 2.5$ (one representative Adam–L-BFGS run per case, with 61, 73, and 111 scored stations out of 140 along the full path for fifth-order SS, eighth-order SS, and the remaining four cases, respectively).

| Mode index | Boundary condition | Sine KAN | B-spline KAN | Chebyshev KAN | MLP |
| --- | --- | ---: | ---: | ---: | ---: |
| 5 | Simply supported | 0.0823 | 0.0943 | 0.0951 | 1.5049 |
| 5 | Clamped | 0.1664 | 1.1462 | 0.0824 | 3.6750 |
| 5 | Periodic | 0.0763 | 0.0853 | 0.0828 | 0.0991 |
| 8 | Simply supported | 0.0613 | 0.0934 | 0.0863 | 4.1203 |
| 8 | Clamped | 0.1251 | 0.2710 | 0.1080 | 5.6563 |
| 8 | Periodic | 0.1068 | 0.0932 | 0.0865 | 0.0899 |

Deflection profiles and modal slope sensitivities at onset ($t = 1$, from a separate 230-station Adam+L-BFGS continuation, Supplementary Fig. S13 and Note 2) explain why the MLP overshoots. On simply supported beams at onset, all three KANs match the finite-element waveforms within 1% in peak deflection and relative $L_2$ norm, whereas the MLP reaches only 1.6% (mode 5) and 0.9% (mode 8) of the reference peak (and 88% and 34% under clamped ends). Because underdeveloped transverse slopes leave more of the prescribed end-shortening in axial compression via Eq. (13b), the same slope deficit underlies the severe reaction overshoots seen in Fig. 5 and Supplementary Fig. S10. Evaluating Eq. (13b) directly on the saved 140-station fields at $t = 1.15$ on the eighth-order simply supported branch in Fig. 5(a) confirms this link: the reduced transverse slopes in the MLP field account for a predicted reaction excess of 0.4175 nN over Sine KAN, matching the recorded 0.4175 nN difference. From a neural tangent kernel perspective (Wang et al., 2022, 2025; Supplementary Note 2 and Table S2), all three KANs display larger absolute target-mode slope sensitivity than the MLP at the training parameter scales across sampled strains, while the normalized target fraction confirms that practical accuracy reflects both basis structure and parameter-scale interaction with Adam.

The boundary factors in Eq. (12a) also help explain why Chebyshev KAN achieves the smallest mean load error on every tested clamped branch (Tables 2–4), whereas Sine KAN leads on the higher-order simply supported branches. Prior to lower-mode projection, the boundary-factored field $w = s_w \widehat{w}$ requires the network to approximate the ratio $w/s_w$ rather than $w$ directly. For a fixed-amplitude symmetric clamped mode $w = A_m[1 - \cos(2m\pi x/L)]$, the quartic clamping factor $s_w = x^2(L-x)^2/L^4$ forces $|w/s_w|$ to approach the finite endpoint value $2(m\pi)^2 A_m$, growing quadratically with mode order $m$. On the normalized $[-1,1]$ input domain used for the higher-order clamped branches (whereas first-mode clamped Chebyshev runs take $x/L \in [0,1]$), Chebyshev polynomials concentrate steep gradients near the endpoints (Mason and Handscomb, 2003), consistent with their lower mean load errors under clamping. Under the quadratic simply supported factor $x(L-x)/L^2$ the endpoint magnitude scales only linearly as $m\pi A_m$, allowing the trainable sine basis to represent higher-order waves more directly.

Across boundary conditions, mode orders, and repeated initializations (Tables 1–4 and Supplementary Tables S1–S3), these controlled benchmarks establish why the sinusoidal edge basis is adopted for general post-buckling analysis. The MLP captures first-mode onset well under all three boundary conditions (Table 1), but overshoots the load near onset by up to 7.64% and 15.92% on the representative fifth- and eighth-order simply supported branches, and by up to 13.61% under clamping (Section 3.3). B-spline KAN delays simply supported onset (19.58%) and degrades under clamping, whereas Chebyshev KAN excels under clamping yet incurs a 52.08% periodic onset error and mean run times 2.3–3.6 times those of Sine KAN (Table 1). Sine KAN maintains low errors across the tested branches, with 0.625% onset error in all 45 first-mode runs, at most 0.25% mean load error in the first- and fifth-mode 15-seed ensembles near onset, and the shortest recorded mean run times among the KANs. We therefore retain this sinusoidal KAN representation for the multidimensional structures in Section 4.

# 4. Applications of Buckling-PIKAN

Following the beam benchmarks in Section 3, we retain the trainable sinusoidal edge functions (labeled Sine KAN in the result figures) and adapt the displacement fields to each geometry. The four cases below advance from smooth two-dimensional load redistribution in square plates (Section 4.1) and symmetry-breaking pattern selection in supported films (Section 4.2) to three-dimensional snap-back in cylindrical shells (Section 4.3) and discrete-layer kink localization in layered van der Waals solids (Section 4.4). Table B.1 (Appendix B.1) and Appendix B.2 summarize their numerical discretizations and initialization settings.

## 4.1 Isotropic square plate

### 4.1.1 Plate model and numerical setup

Moving from one-dimensional beams to two-dimensional continua, the compressed isotropic square plate is a classical benchmark in post-buckling mechanics because out-of-plane deflection redistributes in-plane membrane stresses toward the supported edges, allowing the plate to sustain load well beyond onset (von Kármán et al., 1932; Walker, 1969). Comparing uniaxial and equibiaxial loading further tests whether Buckling-PIKAN resolves both global load–deflection curves and internal stress and energy partitioning. As shown in Fig. 6(a), we consider a square plate of side length $L$ and thickness $h$, with $L/h = 200$ and Poisson's ratio $\nu = 0.3$. Midsurface coordinates $x$ and $y$ have their origin at the plate center, with in-plane displacements $u$ and $v$, and $w$ denoting the transverse deflection. All four simply supported edges remain free to move in plane without tangential traction and carry uniform compressive edge loads $P_x$ and $P_y$, parameterized by $\alpha = P_y/P_x$ (0 for uniaxial and 1 for equibiaxial compression).

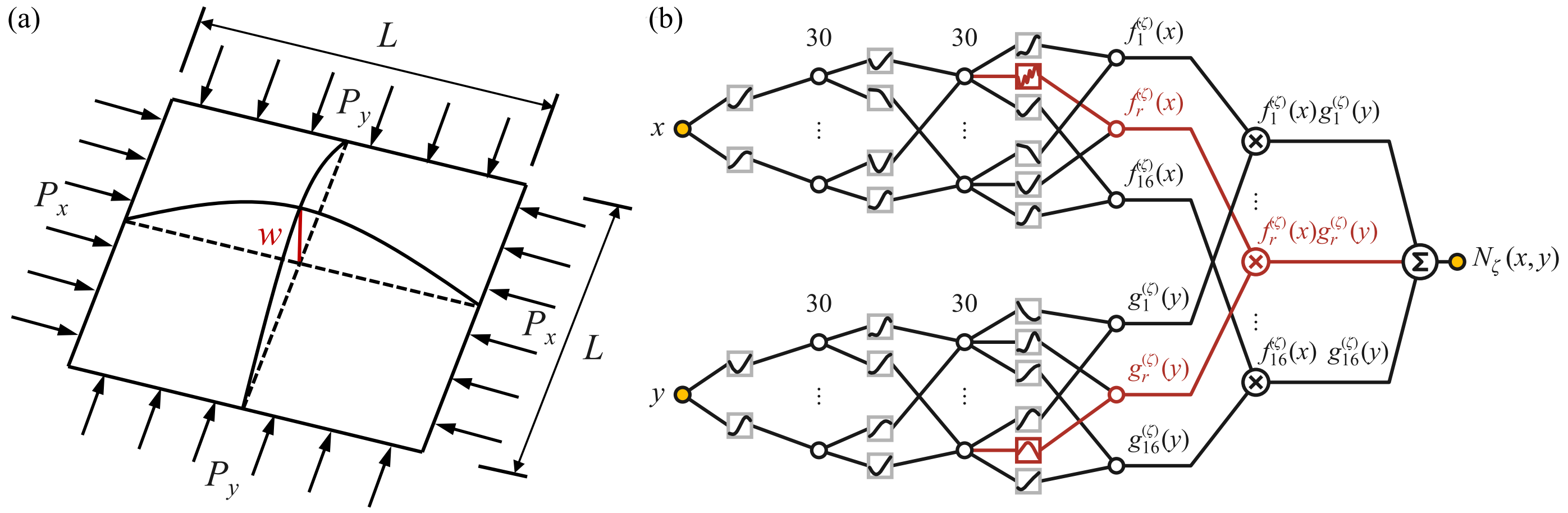

**Fig. 6.** Isotropic square plate benchmark. (a) Simply supported square plate of side length $L$ and thickness $h$ under in-plane compressive edge loads $P_x$ and $P_y$, with transverse deflection $w(x,y)$ and in-plane movable edges with zero tangential traction. (b) Separable two-branch sinusoidal KAN for each displacement field $N_\zeta(x,y)$ ($\zeta \in \{u,v,w\}$). Independent branches in $x$ and $y$, each with two 30-unit hidden layers, produce $R = 16$ pairs of functions $f_r^{(\zeta)}(x)$ and $g_r^{(\zeta)}(y)$, whose pairwise products are summed to form the two-dimensional displacement field.

For the simply supported plate, each linear buckling mode is a product of sinusoidal functions in $x$ and $y$. Exploiting this structure, Buckling-PIKAN adopts the two-branch tensor-product network in Fig. 6(b) (following SPINN and SPIKAN; Cho et al., 2023; Jacob et al., 2025). Each displacement component $\zeta \in \{u,v,w\}$ is parameterized by a pair of independent one-dimensional sinusoidal KANs (each with two hidden layers of 30 units and the edge functions of Eq. (5b)), whose outputs $f_r^{\zeta}(x)$ and $g_r^{\zeta}(y)$ are multiplied elementwise (highlighted in red in Fig. 6(b)) and summed over $R = 16$ product terms to form

$$N_\zeta(x,y) = \sum\nolimits_{r=1}^{R} f_r^{(\zeta)}(x) g_r^{(\zeta)}(y) \tag{17}$$

At fixed rank $R$, evaluating the two one-dimensional branches in Eq. (17) only on the one-dimensional quadrature nodes along each axis reduces branch-network evaluations on an $N_x \times N_y$ Gauss grid from $O(N_x N_y)$ to $O(N_x + N_y)$ while retaining exact analytical derivatives, with the two-dimensional field and energy then assembled on the tensor grid. Moreover, whereas a single product term ($R = 1$) in Eq. (17) constrains each network output $\mathcal{N}_\zeta(x,y)$ so that cross-sections parallel to a given coordinate axis are proportional to a single profile, summing $R = 16$ learned product pairs couples multiple spatial profiles, analogous to classical double-sine expansions (Walker, 1969; Zhang, 2025), enabling non-separable post-buckling distortion as membrane-stress redistribution flattens the plate interior and concentrates curvature near the loaded edges and corners (Fig. 8 and Supplementary Fig. S14b).

To break the out-of-plane reflection symmetry of the flat trivial state without noticeably perturbing the post-buckling path, we add a small fixed first-mode offset $a_f = 10^{-4}h$ (Appendix B.3) to the boundary-factored network output to obtain the total transverse deflection,

$$w(x,y) = a_f \cos\left(\frac{\pi x}{L}\right)\cos\left(\frac{\pi y}{L}\right) + \left(\frac{L^2}{4} - x^2\right)\left(\frac{L^2}{4} - y^2\right) N_w(x,y) \tag{18}$$

Because both the boundary factor and the fixed first-mode offset vanish along $x = \pm L/2$ or $y = \pm L/2$, the trial deflection in Eq. (18) satisfies zero deflection identically on all four edges, while zero normal bending moment emerges naturally from energy stationarity. For the in-plane displacements, subtracting the plate-center values ($u = N_u - N_u(0,0)$, $v = N_v - N_v(0,0)$) removes rigid-body translation while keeping all four edges free to move in plane (Supplementary Note 3). At each load step, the parameters for all three displacement components are optimized jointly by minimizing the total potential energy of the plate,

$$\Pi[u,v,w] = U_m + U_b - W_{\text{ext}} \tag{19}$$

where the energy contributions of the square plate are

$$U_m = \frac{C}{2}\int_{\Omega}\left[\left(u_{,x}+\frac{1}{2}w_{,x}^2\right)^2 + \left(v_{,y}+\frac{1}{2}w_{,y}^2\right)^2 + 2\nu\left(u_{,x}+\frac{1}{2}w_{,x}^2\right)\left(v_{,y}+\frac{1}{2}w_{,y}^2\right) + \frac{1-\nu}{2}\left(u_{,y}+v_{,x}+w_{,x}w_{,y}\right)^2\right]\mathrm{d}A \tag{20a}$$

$$U_b = \frac{D}{2}\int_{\Omega}\left(w_{,xx}^2 + w_{,yy}^2 + 2\nu w_{,xx}w_{,yy} + 2(1-\nu)w_{,xy}^2\right)\mathrm{d}A \tag{20b}$$

$$W_{\text{ext}} = LP_x\left(\overline{u}_{\text{left}}-\overline{u}_{\text{right}}\right) + LP_y\left(\overline{v}_{\text{bottom}}-\overline{v}_{\text{top}}\right) \tag{20c}$$

where $\Omega$ denotes the plate midsurface, commas denote coordinate derivatives, and the edge-averaged in-plane displacements in Eq. (20c) are defined on the four boundaries in Fig. 6(a) by $\overline{u}_{\text{left}} = L^{-1}\int_{-L/2}^{L/2} u(-L/2, y)\,\mathrm{d}y$, $\overline{u}_{\text{right}} = L^{-1}\int_{-L/2}^{L/2} u(L/2, y)\,\mathrm{d}y$, $\overline{v}_{\text{bottom}} = L^{-1}\int_{-L/2}^{L/2} v(x, -L/2)\,\mathrm{d}x$, and $\overline{v}_{\text{top}} = L^{-1}\int_{-L/2}^{L/2} v(x, L/2)\,\mathrm{d}x$. The membrane and bending stiffnesses are $C = Eh/(1-\nu^2)$ and $D = Ch^2/12$, respectively, with Young’s modulus $E$ and Poisson’s ratio $\nu$.

For both uniaxial and equibiaxial compression, each post-buckling branch is traced incrementally over 254 load stations by minimizing Eq. (19) with the energy terms in Eqs. (20a)–(20c). Computed load–deflection paths are validated against the double-sine series solution of Zhang (2025) for a movable-edge simply supported square plate. Reference membrane-force fields are obtained separately from a geometrically nonlinear Abaqus quarter-plate model carrying a first-mode geometric imperfection of amplitude $0.01h$ (Appendix B.3). Each loaded edge has its trapezoidal-mean normal displacement tied to a reference node via a linear multi-point equation, leaving individual edge nodes free to warp in plane. Adjacent FEM increments are linearly interpolated to match the Buckling-PIKAN center deflection. Supplementary Note 3 details the complete trial field, series expansion, and deflection-matching procedure.

### 4.1.2 Post-buckling response and membrane forces

Under uniaxial compression, the axial load reaches $1.58P_{\text{cr}}$ at a center deflection of twice the plate thickness (Fig. 7a), where $P_{\text{cr}} = 4\pi^2 D/L^2$ is the uniaxial critical load per unit edge length of the perfect plate (also used as the membrane-force scale $N_{\text{cr}} = P_{\text{cr}}$ below). Compared with Zhang’s (2025) series solution at matched deflection, Buckling-PIKAN achieves mean and maximum absolute load deviations of 0.146% and 1.180% over $0.2 \leq |w_{\text{c}}|/h \leq 3$ (Fig. 7c).

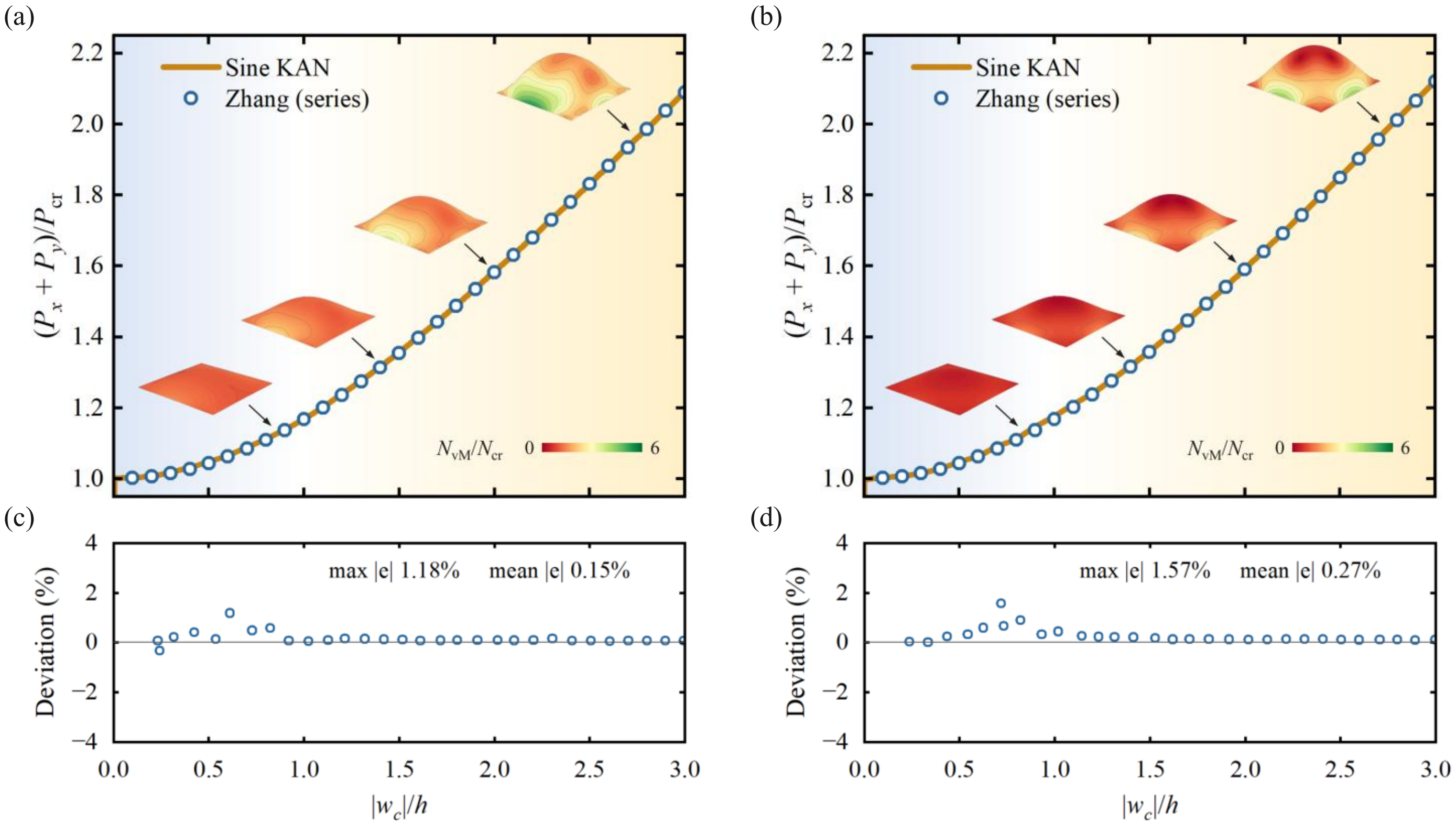

**Fig. 7.** Post-buckling load–deflection paths of the isotropic square plate under (a) uniaxial and (b) equibiaxial compression, with FEM snapshots at $|w_c|/h$ of approximately 0.85, 1.40, 2.00, and 2.75, colored by the equivalent membrane force $N_{vM}/N_{cr}$. (c, d) Corresponding signed relative load deviations $e$ (%) from the analytical series solution, with inset labels reporting the mean and maximum absolute deviations (mean $|e|$ and max $|e|$). Each panel displays 30 representative points, while the reported statistics include all 165 uniaxial and 168 equibiaxial stations within $0.2 \leq |w_c|/h \leq 3$.

Under equibiaxial compression, the combined edge load reaches a nearly identical value of $1.59P_{cr}$ at the same center deflection (Fig. 7b), with mean and maximum deviations of 0.274% and 1.572% over the same range (Fig. 7d). Yet the internal energy partition differs markedly between the two loading modes (Supplementary Fig. S14): at twice the plate thickness, bending accounts for 51.2% of internal strain energy under uniaxial compression versus 66.2% under equibiaxial compression (Fig. S14a). Spatially, local bending energy migrates outward from the central dome at $|w_c|/h \approx 0.85$ toward the edges and corners at $|w_c|/h = 2.00$ and 2.75, concentrating along the loaded edge strips under uniaxial compression while forming fourfold-symmetric corner bands under equibiaxial compression (Fig. S14b).

The internal membrane-force fields show an equally clear contrast (Fig. 8). At the plate center, uniaxial compression produces compressive $N_{xx}$ alongside tensile $N_{yy}$, whereas equibiaxial compression leaves both components slightly tensile with spatial distributions that nearly coincide under a 90° rotation. Evaluated on the common $120 \times 120$ element-center grid against Abaqus FEM, Buckling-PIKAN achieves relative $L_2$ errors for $N_{xx}$ and $N_{yy}$ of 1.60% and 3.49% under uniaxial compression, and 2.81% and 2.26% under equibiaxial compression.

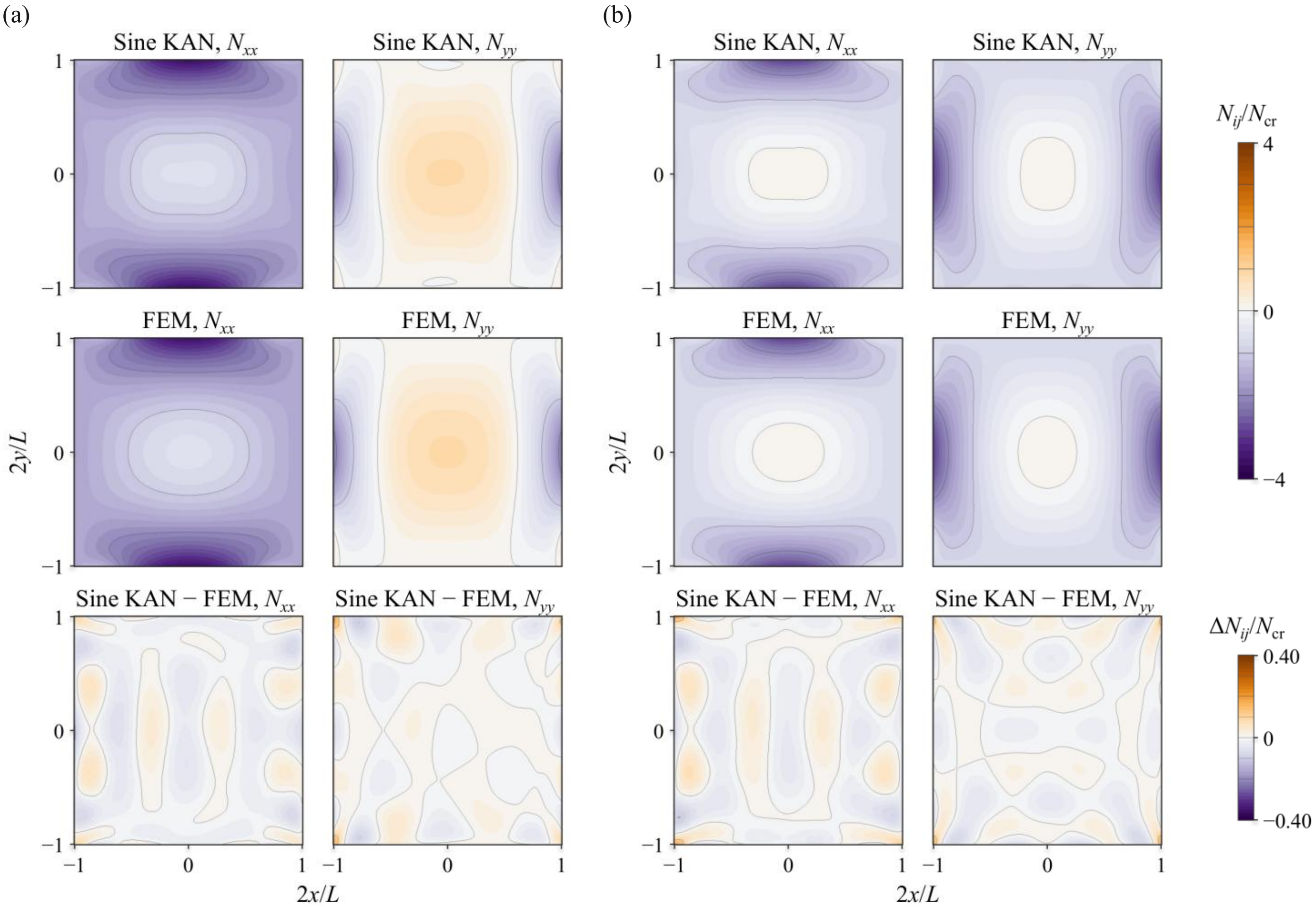

Fig. 8. Normalized membrane force components $N_{xx}/N_{\mathrm{cr}}$ and $N_{yy}/N_{\mathrm{cr}}$ of the isotropic square plate under (a) uniaxial and (b) equibiaxial compression at $|w_{\mathrm{c}}|/h \approx 2$ (with $N_{\mathrm{cr}} = P_{\mathrm{cr}}$). Rows compare Sine KAN, Abaqus FEM, and their signed difference (Sine KAN minus FEM).

## 4.2 Wrinkling of a film on a nonlinear elastic substrate

Unlike a finite square plate whose deflection grows along a single symmetric post-buckling branch, a stiff thin film bonded to a compliant nonlinear substrate undergoes spontaneous transitions across competing two-dimensional wrinkle patterns, a mechanism central to stretchable electronics and surface patterning (Sun et al., 2006; Cai et al., 2011; Su et al., 2012). Following Zhu (2025), we examine a thin film of thickness $h = 100\,\mathrm{nm}$ resting on a nonlinear elastic foundation over a square periodic cell $\Omega$ of side $L = 100\,\mathrm{\mu m}$, subjected to uniform equibiaxial compressive stress $\sigma_0$ and transverse pressure $p$ (Fig. 9a). Taking the doubly periodic deflection $w(x, y)$ positive opposite to the applied pressure, equilibrium states at prescribed $\sigma_0$ and $p$ render stationary the total potential energy over $\Omega$,

$$\Pi[w] = \int_{\Omega} \left[ \frac{B}{2} (\nabla^2 w)^2 - \frac{\sigma_0 h}{2} |\nabla w|^2 + \frac{k_2}{2} w^2 + \frac{k_4}{4} w^4 + pw \right] \mathrm{d}A \tag{21}$$

where $B = Eh^3/[12(1 - \nu^2)]$ is the film bending stiffness, with $E = 10\,\mathrm{GPa}$ and $\nu = 0.5$. The linear and cubic coefficients of the substrate reaction are $k_2 = 500\,\mathrm{MPa/mm}$ and $k_4 = 3 \times 10^8\,\mathrm{MPa/mm^3}$, respectively. At $p = 0.1\,\mathrm{MPa}$, the uniformly deflected state loses stability at the critical compressive stress $\sigma_{\mathrm{c}} = 15.41\,\mathrm{MPa}$. We report the applied compression as the stress ratio $\sigma_0/\sigma_{\mathrm{c}}$.

Double periodicity in Eq. (21) is enforced identically by encoding $x$ through $c_x = \cos(2\pi x/L)$ and $s_x = \sin(2\pi x/L)$, with analogous definitions for $c_y$ and $s_y$, guaranteeing identical feature values on opposite cell edges. Because two-dimensional wrinkles are spatially oscillatory and couple variations along both $x$ and $y$, we supply all eight features (the four single-axis periodic coordinates and their four bilinear cross-products) to the sinusoidal KAN, giving the dimensionless deflection

$$\psi(x,y) = qw(x,y) = \mathcal{N}\left(c_x, s_x, c_y, s_y, c_xc_y, c_xs_y, s_xc_y, s_xs_y\right) \tag{22}$$

where $q = \sqrt{\sigma_0 h/2B}$, and the network $\mathcal{N}$ additionally includes a trainable uniform-deflection offset for the pressurized film. The network uses three 48-unit hidden layers with ten sine terms per edge (Eq. 5b, Fig. 9b, and Table B.1).

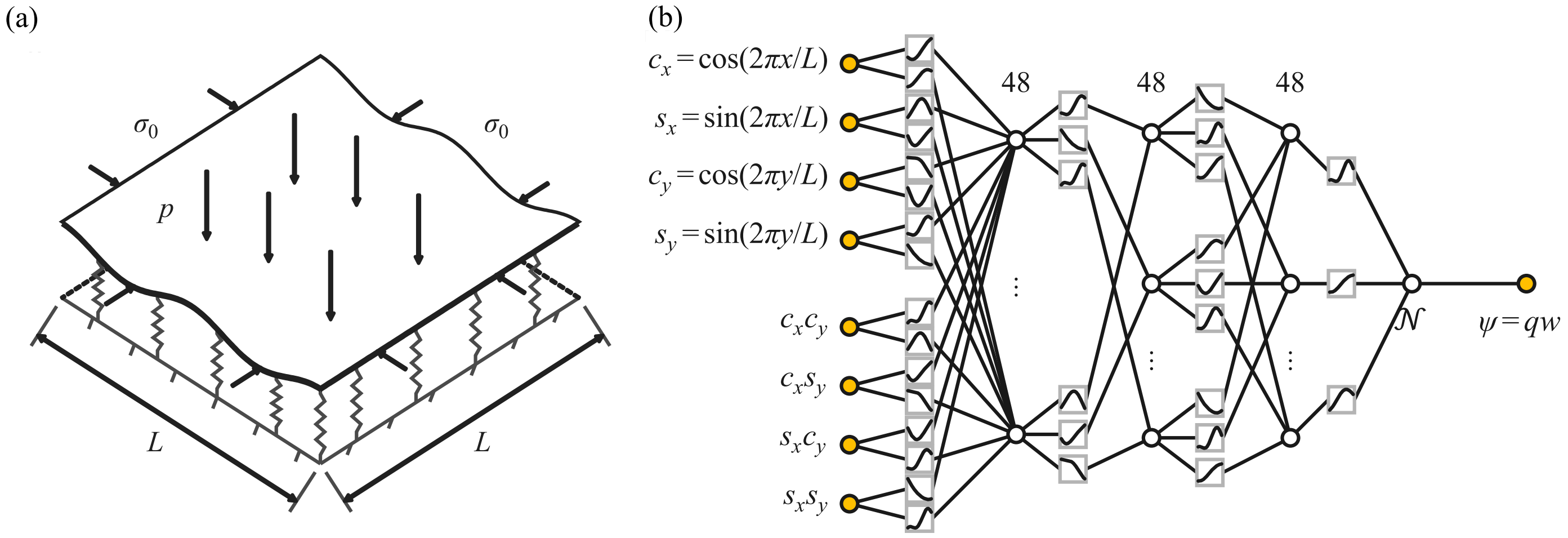

**Fig. 9.** Wrinkling of a supported thin film. (a) Square periodic cell of side $L$ under equibiaxial compressive stress $\sigma_0$ and uniform transverse pressure $p$ on a nonlinear elastic foundation. (b) Three-hidden-layer sinusoidal KAN (48 units per layer) taking the four single-axis periodic features ($c_x$, $s_x$, $c_y$, $s_y$) and their four bilinear cross-products as inputs to output the dimensionless deflection $\psi = qw$.

Substituting Eq. (22) into Eq. (21), we evaluate spatial derivatives via periodic-grid Fourier differentiation and independently minimize the dimensionless energy at each load with Adam followed by L-BFGS. For reference, we solve the Euler–Lagrange equilibrium equation of Eq. (21) at the same loads and grid resolutions using a semi-implicit Fourier spectral method implemented in MATLAB (following Zhu, 2025). The network starts from the same initial weights at every stress level, whereas the Fourier spectral solver starts from a separate random deflection field. We therefore compare the wrinkle patterns and their characteristic scales without requiring identical orientations.

Figure 10(a) compares representative wrinkle patterns predicted by Buckling-PIKAN and the Fourier spectral solver across increasing compression. Both methods produce hexagonal spot arrays at a stress ratio of 1.09. At 1.11, two of five independent spectral runs yielded straight stripes. The representative spectral solution shown in Fig. 10(a) and included in Fig. 10(b) and the 37-load averages forms parallel stripes oriented differently from the Buckling-PIKAN solution, reflecting competing stripe orientations of nearly equal wavelength in the periodic cell. At higher compression, the stripes turn back on themselves in both solutions at 1.17 and form labyrinthine patterns at 1.69.

We measure wrinkle amplitude by $A_{\mathrm{RMS}} = \sqrt{2}\mathrm{std}_{\Omega}(w)$ and determine the dominant wavelength from the principal ring of the two-dimensional Fourier spectrum. As the stress ratio increases from 1.03 to 1.83, both methods predict an increase in wrinkle amplitude and an overall decrease in dominant wavelength (Fig. 10b). Across the 37 paired stress levels, Buckling-PIKAN agrees with the Fourier spectral solver within mean absolute percentage differences of 0.49% in amplitude, 0.36% in dominant wavelength, and 1.10% in dimensionless energy density. Under the fixed-budget Adam–L-BFGS protocol, the normalized global $L_2$ force-balance residual of Buckling-PIKAN ranges from $2.13 \times 10^{-3}$ to $5.24 \times 10^{-2}$ across the 37 stress levels, compared with $2.17 \times 10^{-12}$ to $6.26 \times 10^{-5}$ for the Fourier spectral solver (Supplementary Table S4).

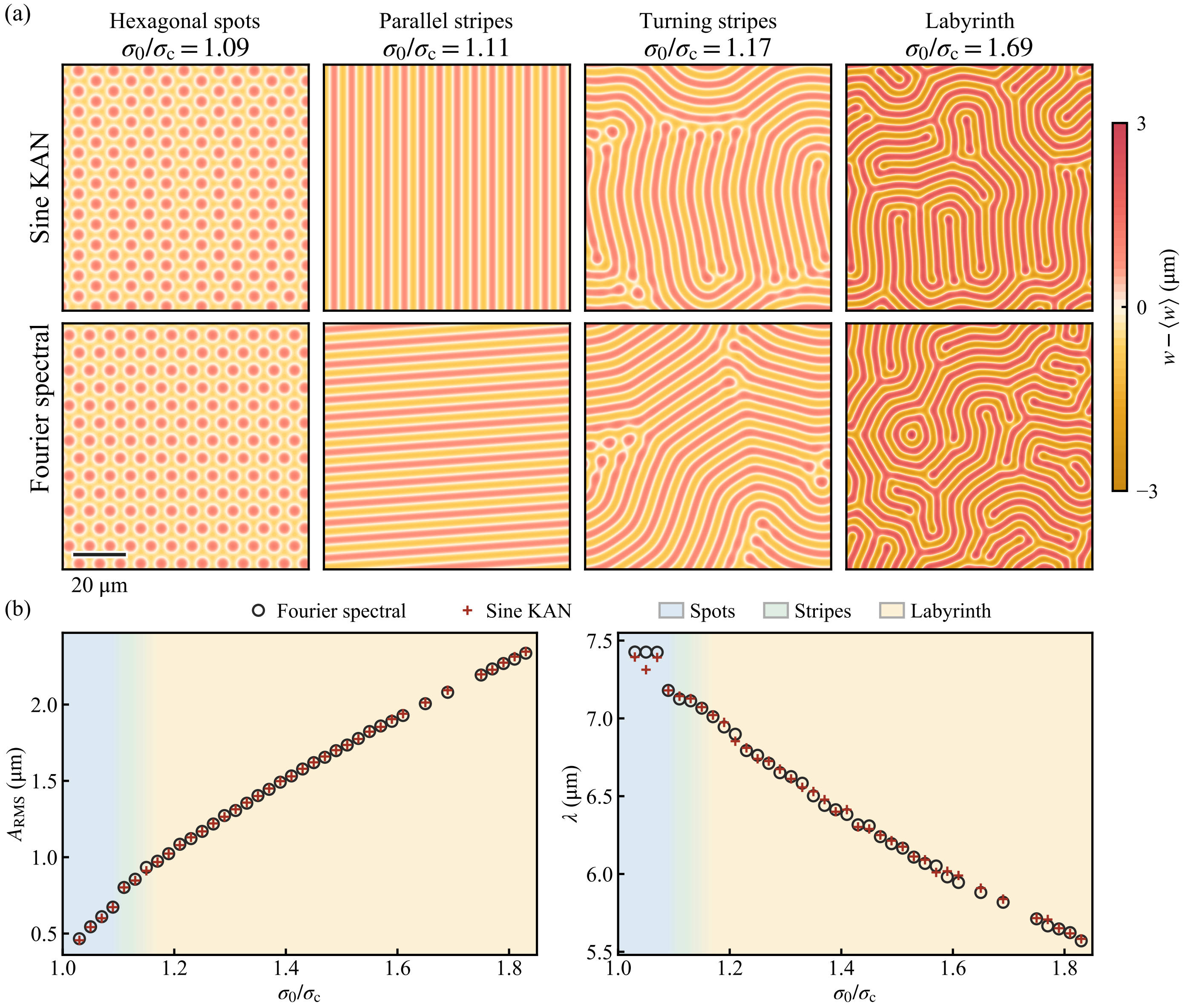

**Fig. 10.** Wrinkling of a supported thin film under equibiaxial compression. (a) Mean-subtracted deflection $w - \langle w \rangle$ predicted by Sine KAN (top row) and the Fourier spectral solver (bottom row) at stress ratios $\sigma_0/\sigma_c = 1.09$ (hexagonal spots), $1.11$ (parallel stripes), $1.17$ (turning stripes), and $1.69$ (labyrinthine patterns), with scale bar 20 μm. (b) Wrinkle amplitude $A_{RMS}$ (left) and dominant wavelength $\lambda$ (right) versus stress ratio $\sigma_0/\sigma_c$ across the spot, stripe, and labyrinth regimes.

## 4.3 Buckling of cylindrical shells under axial compression

### 4.3.1 Shell models and network formulation

Axially compressed cylindrical shells pose a more severe challenge than flat plates because closely spaced buckling modes and strong imperfection sensitivity can drive abrupt collapse and unstable snap-back well below the classical critical load (Southwell, 1914; Hutchinson and Thompson, 2018; Hilburger, 2020). We consider two axially compressed cylinders spanning smooth axisymmetric bulging and unstable non-axisymmetric snap-back: a short shell with an axisymmetric imperfection and a longer shell with a non-axisymmetric imperfection. Figure 11(a) defines the axial coordinate $x$, the circumferential angle $\theta$, and the prescribed end-shortening $\delta$. Both shells have a nominal midsurface radius $R = 100$ mm, thickness $t = 0.5$ mm, Young’s modulus $E = 3500$ MPa, and Poisson’s ratio $\nu =$ 0.30. In both models, Buckling-PIKAN represents the displacement measured from the initially imperfect midsurface and minimizes the resulting shell potential energy.

The short shell has length $L = 12.22\ \mathrm{mm}$ and carries a circumferentially uniform radial imperfection $w_0(x)$ forming a single axial half-wave, giving the initial midsurface radius

$$R_0(x) = R + w_0(x) = R + 0.05t\sin\left(\frac{\pi x}{L}\right) \tag{23a}$$

Both ends are simply supported with zero radial displacement and free rotation, while axial shortening is prescribed via $u(0) = 0$ and $u(L) = -\delta$.

For the longer shell ($L = 100\ \mathrm{mm}$), the initial imperfection is taken from the first linear buckling mode of the perfect cylinder under axial compression, whose radial component has four axial half-waves and twelve circumferential waves. Scaling the three translational components of this normalized mode by $0.1t$ and adding them to the perfect midsurface gives

$$\boldsymbol{X}_a^0 = \boldsymbol{X}_a + (0.1t)\,\widehat{\boldsymbol{d}}_a \tag{23b}$$

where $\boldsymbol{X}_a$ is the position of node $a$ on the perfect midsurface and $\widehat{\boldsymbol{d}}_a$ is its modal displacement normalized by the maximum absolute Cartesian translational component across all nodes. The lower end ring is fully fixed, whereas the upper ring undergoes the prescribed axial displacement $-\delta$, with lateral translation and tilt restrained and rotation about the shell axis free.

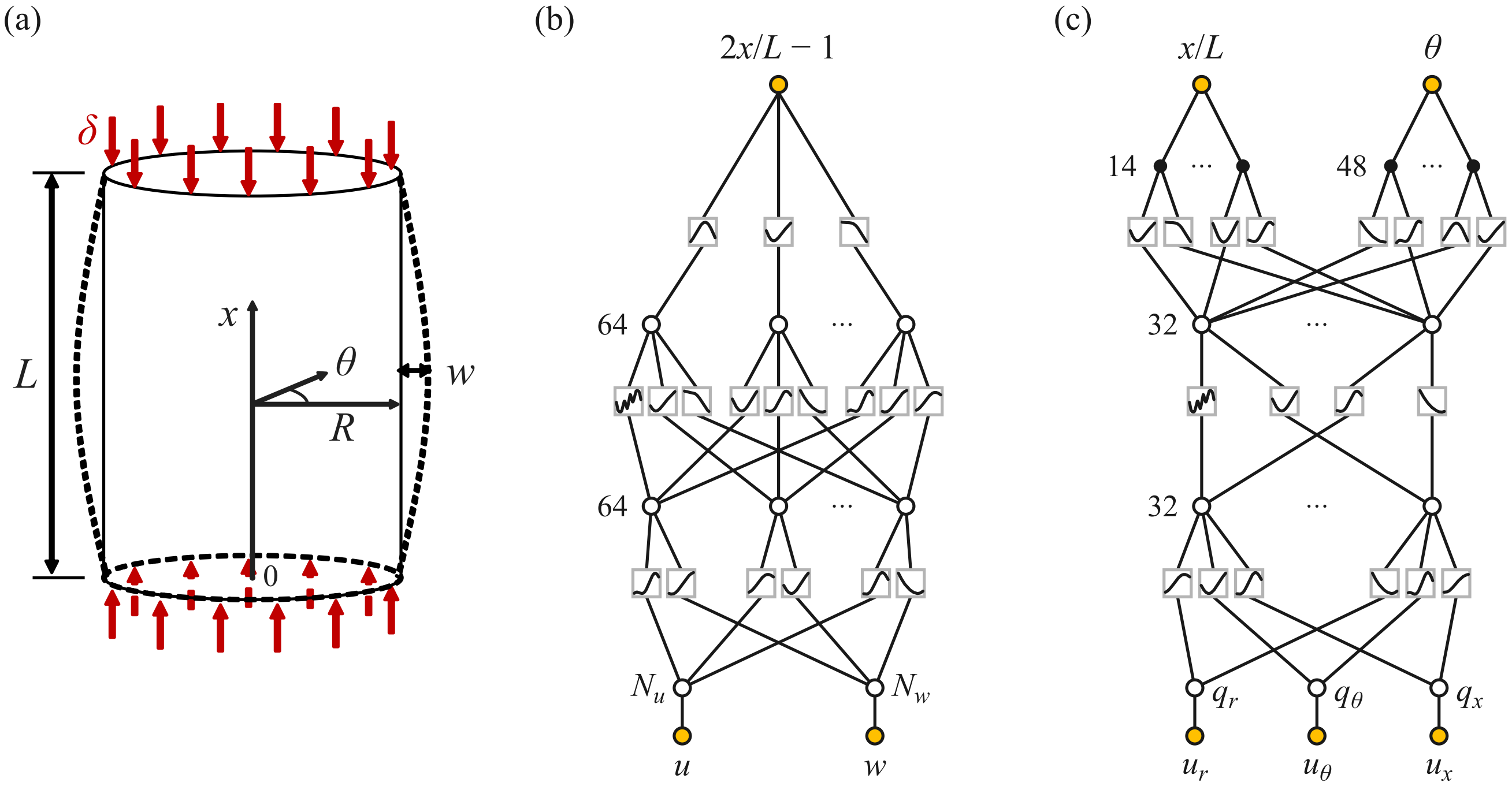

Fig. 11. Axially compressed cylindrical shells. (a) Cylinder geometry (length $L$, nominal radius $R$, axial coordinate $x$, circumferential angle $\theta$, and radial deflection $w$) and prescribed end-shortening $\delta$. (b) Sinusoidal KAN for the axisymmetric short shell, mapping $2x/L - 1$ to raw outputs $N_u$ and $N_w$. (c) Shared sinusoidal KAN for the longer shell with a twelve-wave circumferential imperfection, mapping 14 axial and 48 circumferential fixed input features (small solid dots) through hidden nodes (open circles) to raw outputs $q_r$, $q_\theta$, and $q_x$.

Both networks use the edge functions of Eq. (5b), with eight learnable sine terms per edge. For the short shell, axial symmetry reduces the displacement field to an axial displacement $u(x)$ and an outward-positive radial displacement $w(x)$. The network in Fig. 11(b) therefore takes $2x/L - 1$ as its sole input and produces $N_u$ and $N_w$ through two hidden layers of 64 units each (Table B.1). With $s = x/L$, the admissible displacements are

$$u(x) = -\delta s + S_u\, s(1-s)N_u \tag{24a}$$

$$w(x) = S_w\, s(1-s)N_w \tag{24b}$$

where $S_u = 0.5\ \mathrm{mm}$ and $S_w = 1\ \mathrm{mm}$. Within axisymmetric shallow-shell theory, the total potential energy at prescribed end-shortening reduces to the membrane and bending energies of this admissible field,

$$\Pi[u,w] = 2\pi R \int_0^L \left[\frac{C}{2}\left(\varepsilon_x^2 + 2\nu\varepsilon_x\varepsilon_\theta + \varepsilon_\theta^2\right) + \frac{D}{2}\, w_{,xx}^2\right] \mathrm{d}x \tag{25}$$

where $C = Et/(1-\nu^2)$ and $D = Et^3/[12(1-\nu^2)]$ are the membrane and bending stiffnesses, and the axial and circumferential strains are

$$\varepsilon_x = u_{,x} + w_{0,x}w_{,x} + \frac{1}{2}w_{,x}^2 \tag{26a}$$

$$\varepsilon_\theta = \frac{w}{R} \tag{26b}$$

In Eq. (26a), because $w$ is measured from the imperfect midsurface, the initial slope $w_{0,x}$ enters the axial strain through its coupling with $w_{,x}$. At each loading station, the axial reaction load is extracted by automatic differentiation as $P = \partial\Pi/\partial\delta$ at fixed network parameters.

For the longer shell, the twelve-wave imperfection in Eq. (23b) is non-axisymmetric, so the trial field must allow all three displacement components to vary with both $x$ and $\theta$. Circumferential harmonic features ($n_\theta = 1, \ldots, 24$, 48 inputs) enforce $2\pi$-periodicity with arbitrary phase, distinguish angular locations through the fundamental mode ($n_\theta = 1$), and accommodate quadratic coupling of $n_\theta = 12$ to its second harmonic ($n_\theta = 24$) without prematurely restricting intermediate circumferential modes. Fourteen additional axial features capture smooth global trends, multi-half-wave modes, and end-bending boundary layers (explicit definitions in Appendix B.4). All 62 fixed features enter a shared two-hidden-layer Sine KAN of width 32 (Fig. 11c and Table B.1), evaluated on a $400 \times 80$ structured reference mesh (81 axial rings indexed from 0 at the lower end to 80 at the upper end, with 400 nodes per ring, $x$ and $\theta$ defined on the perfect midsurface, and $u_r$ positive outward). Under standard displacement-controlled continuation (Section 2.3), its outputs $(q_r, q_\theta, q_x)$ directly give the interior nodal displacements $(u_r, u_\theta, u_x)$, while the end rings satisfy

$$(u_r, u_\theta, u_x)|_{x=0} = (0,0,0) \tag{27a}$$

$$(u_r, u_\theta, u_x)|_{x=L} = \left(0, \overline{q}_{\theta,L}, -\delta\right) \tag{27b}$$

where $\overline{q}_{\theta,L}$ is the mean circumferential output along the upper ring, providing a uniform tangential displacement that represents free small-angle axial rotation. Applying this admissible displacement field to the imperfect reference midsurface yields the deformed geometry for the discrete shell potential energy,

$$\Pi[u_r, u_\theta, u_x] = U_m + U_b + U_c \tag{28}$$

where $U_m$ is the membrane energy obtained from the change in surface metric, $U_b$ is the bending energy obtained from changes in the normal jump between adjacent elements, and $U_c$ penalizes changes in the end-element normals relative to their reference directions, corresponding to the boundary-restraint term $U_\partial$ in Eq. (2).

At each loading station, Buckling-PIKAN minimizes the shell potential energy $\Pi$ with respect to the network parameters $\boldsymbol{\Theta}$. Along the targeted twelve-wave branch of the longer cylinder, however, the end-shortening $\delta$ turns back over a multi-valued range before increasing again, so standard displacement-controlled continuation jumps directly to a post-fold state and skips the intervening snap-back segment. In computational mechanics, non-monotonic paths are classically traced by modified Riks arc-length continuation (Riks, 1979; Crisfield, 1981), which advances in load–displacement space to solve discrete equilibrium equations directly across turning points and segments with indefinite Hessians. Within an energy-minimization solver at fixed $\delta$, by contrast, equilibria that are saddle points of $\Pi$ within the admissible trial space are not local minima and are bypassed by unconstrained minimization. To traverse the fold variationally, we draw on the auxiliary-restraint principle of probe-based continuation (Thompson and Sieber, 2016; Neville et al., 2020; Shen et al., 2021a, 2021b): virtual kinematic probes temporarily stabilize an unstable state along a monotonic deformation measure. When the remaining degrees of freedom are in equilibrium and the probe reactions vanish, the probes exert no force and can be removed to recover an equilibrium of the unprobed shell.

In axially compressed cylinders, localized point probes have been used to locate shell saddles and trace single-dimple paths (Thompson and Sieber, 2016; Shen et al., 2021b), but they apply concentrated radial forces and require pre-selecting dimple locations. Adapting the zero-reaction principle to a global twelve-wave mode, we instead control the distributed root-mean-square (RMS) radial displacement, which avoids inward–outward signed cancellation, is insensitive to circumferential phase, and requires no pre-selected dimple sites. Because the radial RMS amplitude grows monotonically across the targeted snap-back segment, Buckling-PIKAN can advance in a prescribed amplitude $a^* > 0$ while solving for $\delta$ as a scalar unknown.

A single global RMS constraint fixes only the overall mean-square deflection and still allows energy minimization to localize buckling into one axial half while the opposite half unloads. In analogy with paired probes and a midspan rotational restraint used to suppress symmetry breaking across limit points in arches (Neville et al., 2020), we partition the off-midspan interior nodes about midspan ring 40 into equal-sized lower and upper halves, $H_{\mathrm{l}}$ on rings 1–39 and $H_{\mathrm{u}}$ on rings 41–79 (with subscripts l and u denoting lower and upper). Denoting their RMS radial displacements by $a_{\mathrm{l}}$ and $a_{\mathrm{u}}$, we prescribe equal targets $a_{\mathrm{l}} = a_{\mathrm{u}} = a^*$. This two-half partition matches the nominal geometry, radial and end-normal restraints, and four-half-wave imperfection in Eq. (23b), and is corroborated by the unconstrained Abaqus modified Riks paths in Section 4.3.2, where the two halves naturally maintain nearly equal RMS amplitudes whereas finer three-zone axial partitions show substantially larger interior than end amplitudes. Equal half-shell control thus suppresses upper–lower amplitude drift without restricting intra-half dimple redistribution (Appendix B.4).

This amplitude-controlled continuation is implemented as a two-level loop spanning 15 equally spaced targets $a^*$ determined solely from the pre-fold and post-fold standard continuation states of Buckling-PIKAN (Supplementary Note 4). In the inner loop, for a given target $a^*$ with $a_{\mathrm{l}} = a_{\mathrm{u}} = a^*$ and a trial end-shortening $\delta$, the solver rescales the raw radial output $q_r$ of the shared Sine KAN on each half before evaluating $\Pi$,

$$u_r = \frac{a_h}{r_h} q_r \tag{29a}$$

where $h \in \{\mathrm{l}, \mathrm{u}\}$ indexes the lower and upper halves $H_h$ ($j \in H_h$, $N_h = 15{,}600$ nodes each), $r_h = \sqrt{\frac{1}{N_h} \sum_{j \in H_h} q_{r,j}^2} > 0$ is the RMS of the raw radial output over $H_h$, and $s_h = a_h / r_h$ defines the half-shell scale factor. On the midspan ring, $q_r$ is scaled by the symmetry-preserving geometric mean $(s_{\mathrm{l}} s_{\mathrm{u}})^{1/2}$, while $q_\theta$ and $q_x$ remain unscaled. Because Eq. (29a) satisfies both half-shell RMS constraints identically for any $\boldsymbol{\Theta}$ with $r_{\mathrm{l}}, r_{\mathrm{u}} > 0$ and without penalty weights, the inner loop minimizes the rescaled potential energy $\Pi$ directly over $\boldsymbol{\Theta}$. At fixed $\boldsymbol{\Theta}$, differentiating $\Pi$ with respect to $a_{\mathrm{l}}$ and $a_{\mathrm{u}}$ as independent scalar inputs at fixed $\delta$ yields the generalized constraint forces $\lambda_{\mathrm{l}}$ and $\lambda_{\mathrm{u}}$ conjugate to the two half-shell amplitudes, whereas differentiating with respect to $\delta$ at fixed $a_{\mathrm{l}}$ and $a_{\mathrm{u}}$ yields the axial reaction $P = \partial \Pi / \partial \delta$ (Appendix B.4). At fixed $\boldsymbol{\Theta}$ and $\delta$, a simultaneous equal increment $\mathrm{d}a_{\mathrm{l}} = \mathrm{d}a_{\mathrm{u}} = \mathrm{d}a^{*}$ leaves the end-ring displacements unchanged, generating an admissible interior radial virtual displacement with first-order energy variation $\mathrm{d}\Pi|_{\boldsymbol{\Theta},\delta} = (\lambda_{\mathrm{l}} + \lambda_{\mathrm{u}})\,\mathrm{d}a^{*}$. Because the physical cylinder is loaded exclusively through axial end-shortening, with no external radial force on its interior, this virtual displacement performs no external work. By the principle of virtual work, a necessary condition for an unprobed equilibrium is that the net constraint reaction along the common-amplitude direction vanish, which in terms of the two generalized constraint forces reads

$$\lambda_{\mathrm{l}} + \lambda_{\mathrm{u}} = 0 \tag{29b}$$

where $\lambda_{\mathrm{l}} = \frac{\partial \Pi}{\partial a_{\mathrm{l}}}$ and $\lambda_{\mathrm{u}} = \frac{\partial \Pi}{\partial a_{\mathrm{u}}}$. In the outer loop, a bounded scalar secant iteration updates $\delta$ to drive $\lambda_{\mathrm{l}} + \lambda_{\mathrm{u}}$ toward zero, re-optimizing $\boldsymbol{\Theta}$ in the inner loop at each trial value.

Rather than introducing localized point probes with separate equilibrium equations for each probe reaction (Shen et al., 2021a), our variational formulation enforces both half-shell constraints identically through Eq. (29a) and adjusts only the scalar end-shortening $\delta$ to drive the symmetric sum $\lambda_{\mathrm{l}} + \lambda_{\mathrm{u}}$ toward zero in Eq. (29b). Because Eq. (29b) constrains only the sum $\lambda_{\mathrm{l}} + \lambda_{\mathrm{u}}$ and leaves the antisymmetric reaction $\lambda_{\mathrm{l}} - \lambda_{\mathrm{u}}$ free, whether the individual reactions remain small is checked a posteriori (Section 4.3.2 and Supplementary Note 4). The same variational strategy can be applied to other axially balanced thin-shell folds when a monotonic distributed amplitude guides the inner minimization along the targeted branch and admits a well-posed scalar outer root search, whereas axially asymmetric imperfections or off-midspan localized dimples ($a_{\mathrm{l}} \neq a_{\mathrm{u}}$) require releasing equal half-shell targets in a multi-parameter outer loop or adopting arc-length continuation. Appendix B.4 details the 62-feature parameterization, two-half RMS partition, discrete shell energies, sum-and-difference reaction decomposition, and reference finite-element settings, while Supplementary Note 4 documents the continuation schedule and a posteriori residual checks.

Reference finite-element simulations are performed in Abaqus/Standard 2024 using the same nominal geometry, material properties, and end conditions (Dassault Systèmes, 2025). The short shell is discretized with 60 axisymmetric shell elements under geometrically nonlinear static displacement control. For the longer shell, two structured full-circumference thin-shell meshes are constructed, a baseline $400 \times 80$ mesh matching Buckling-PIKAN and an $800 \times 160$ mesh as a refined reference, with the first linear buckling mode extracted independently on each perfect mesh to build Eq. (23b) and the post-buckling paths traced via modified Riks arc-length continuation (Riks, 1979; Crisfield, 1981). Element formulations, rigid end-ring constraints, and step settings are summarized in Appendix B.4 and Supplementary Note 4.

### 4.3.2 Post-buckling paths and displacement fields

For the short shell, the axial reaction increases nonlinearly with end-shortening at a progressively decreasing slope (Fig. 12a), matching Abaqus across the 60 continuation stations at common $\delta$ with a mean absolute relative load difference of $0.29\%$ and a maximum of $0.71\%$ at $\delta = 0.15\,\mathrm{mm}$. At $\delta = 0.15\,\mathrm{mm}$, Buckling-PIKAN and Abaqus both develop an annular midspan bulge peaking at approximately $0.69\,\mathrm{mm}$ (Fig. 12b), with Buckling-PIKAN exceeding Abaqus across the 59 interior finite-element nodes by at most $0.0014\,\mathrm{mm}$ (Fig. 12c). An independent spectral solution of Eq. (25) agrees with Buckling-PIKAN in axial load to within $0.0006\%$ across all 60 stations (Supplementary Note 4), showing that the $0.29\%$ load difference reflects formulation and discretization differences between the shallow-shell model and the Abaqus axisymmetric shell model rather than neural approximation error.

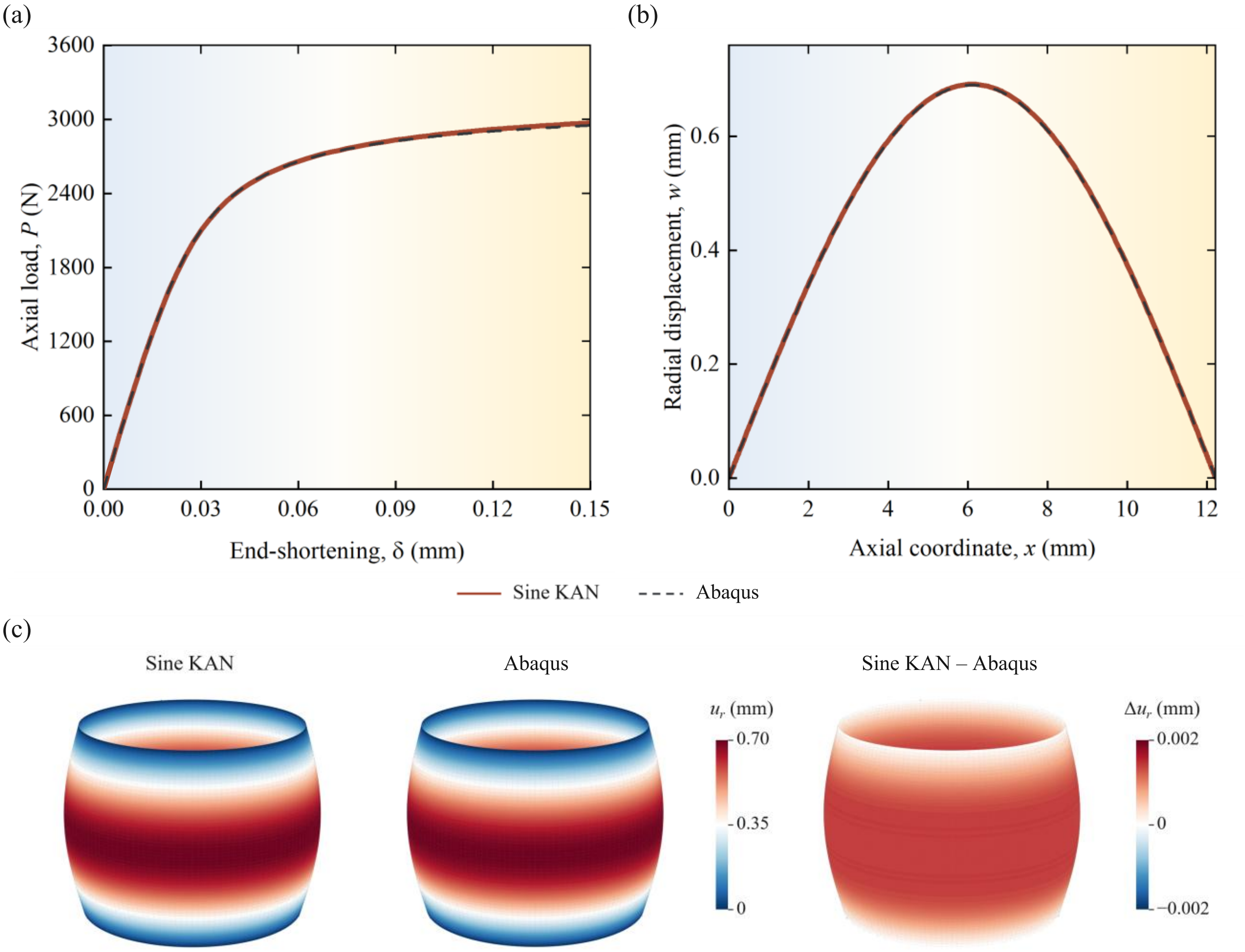

**Fig. 12.** Axisymmetric post-buckling of the short cylindrical shell. (a) Axial reaction load $P$ (N) versus end-shortening $\delta$ (mm) compared with Abaqus, with the unloaded origin $(0,0)$ included for reference. (b) Axial distribution of radial deflection $w$ along the shell meridian at $\delta = 0.15\,\mathrm{mm}$. (c) Deformed axisymmetric contours and signed radial-displacement difference (Sine KAN minus Abaqus) at the same end-shortening ($u_r = w$ for the axisymmetric shell, with radial displacements and axial distances magnified 22 and 14 times, respectively).

The longer shell instead exhibits abrupt snap-back near $\delta = 0.20\,\mathrm{mm}$, with end-shortening retreating to about $0.19\,\mathrm{mm}$ before rising again along the 62-state path comprising 31 pre-fold, 15 amplitude-controlled, and 16 post-fold stations (Fig. 13a). Across the 15 fold stations traced via Eqs. (29a)–(29b), end-shortening discrepancies at matched maximum radial displacement magnitude $\max|u_r|$ stay below $2.6 \times 10^{-4}\,\mathrm{mm}$ against the baseline Abaqus reference and do not exceed $1.11 \times 10^{-3}\,\mathrm{mm}$ against the refined reference. Without a half-shell constraint, both Abaqus modified Riks paths keep $|a_\mathrm{l} - a_\mathrm{u}| < 4 \times 10^{-9}\,\mathrm{mm}$ across all 81 frames, independently confirming nearly equal half-shell amplitudes along the unconstrained branch. At $\delta = 0.43\,\mathrm{mm}$, relative to the baseline Abaqus reference that shares the same initial imperfection, Buckling-PIKAN aligns all twelve circumferential waves at the upper-half deepest dimple ring $x = 66.25\,\mathrm{mm}$ (Fig. 13b) and matches the midsurface diamond dimples with a $0.55\%$ relative RMS radial-displacement difference (Fig. 13c).

Along each ordered load–shortening path (Supplementary Note 4 and Supplementary Fig. S15), Buckling-PIKAN reproduces the post-fold re-stiffening and reaches a first discrete load peak of $2158.8\,\mathrm{N}$ at $\delta = 0.2000\,\mathrm{mm}$, compared with $2171.5\,\mathrm{N}$ and $2156.3\,\mathrm{N}$ for the baseline and refined Abaqus paths. Across the 60 of 62 stations that are branch-matched at common $\delta$ without extrapolation, Buckling-PIKAN matches the baseline $400 \times 80$ Abaqus loads with a mean absolute relative difference of $0.19\%$ and a maximum of $0.69\%$. Across the 15 amplitude-controlled states, the individual generalized constraint forces remain small ($|\lambda_\mathrm{l}|, |\lambda_\mathrm{u}| < 0.062\,\mathrm{N}$). Under the 25-round L-BFGS limit, the Euclidean norm of the unconstrained nodal force residual across all free degrees of freedom remains $2.81$–$3.24\,\mathrm{N}$, or $2.86\%$–$3.82\%$ of the Euclidean norm of the upper-ring axial nodal reactions (Supplementary Note 4).

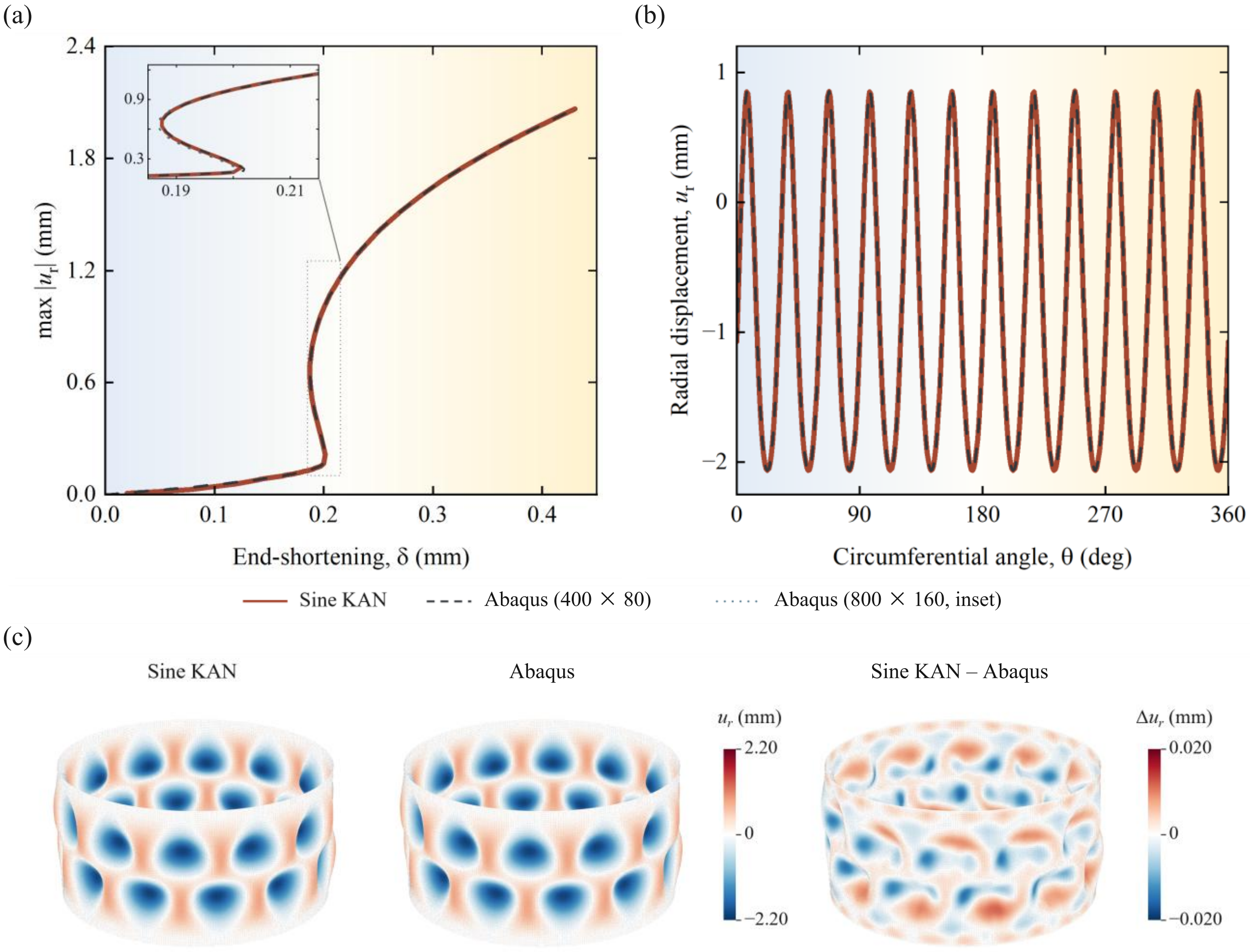

**Fig. 13.** Snap-back and diamond-shaped buckles in the longer cylindrical shell. (a) Maximum radial displacement magnitude $\max|u_r|$ versus end-shortening $\delta$ through snap-back (the inset compares the baseline $400 \times 80$ and refined $800 \times 160$ Abaqus modified Riks paths across the two turning points, and the corresponding axial load–shortening curve is shown in Supplementary Fig. S15). (b) Circumferential radial-displacement profile along the upper-half deepest dimple ring $x = 66.25\,\mathrm{mm}$ at $\delta = 0.43\,\mathrm{mm}$, compared with the baseline Abaqus reference. (c) Deformed three-dimensional contours and signed radial-displacement difference (Sine KAN minus baseline Abaqus) at $\delta = 0.43\,\mathrm{mm}$ (radial displacements magnified fivefold).

## 4.4 Buckling and kink formation in layered van der Waals solids

### 4.4.1 Layered model and network setup

Layered van der Waals (vdW) solids provide a demanding final test because weak interlayer shear couples discrete atomic sheets into thickness-dependent instabilities ranging from collective arching to internal folding and sharp kink localization (Pan et al., 2019; He et al., 2025; Liu et al., 2026). We model axial compression using the general layered model for van der Waals materials (GLv) of Liu et al. (2026) for two geometries. In the periodic bulk (Fig. 14a), every layer is a vertical translate of the red representative layer, so its axial displacement $u(s)$ and transverse displacement $w(s)$ (with $s$ denoting the reference axial coordinate) specify the deformation of every layer. In the finite stack (Fig. 14b), the two outer surfaces are free and each layer has its own displacement field. At each prescribed shortening, Buckling-PIKAN evaluates the layer and interface energies from these displacement fields and minimizes their sum per unit transverse width.

For layer $i$ of the finite stack, the stretching and bending energy density is

$$U_{\text{intra}}^{(i)} = \frac{\overline{E}^{*}}{2}\varepsilon_i^2 + \frac{D_{\text{m}}}{2}\left(u_{i,xx}^2 + w_{i,xx}^2\right) \tag{30a}$$

$$\varepsilon_i = u_{i,x} + \frac{1}{2}\left(u_{i,x}^2 + w_{i,x}^2\right) \tag{30b}$$

where $u_i$ and $w_i$ are the axial and transverse displacements of layer $i$, $\varepsilon_i$ is its intralayer Green–Lagrange axial strain, $\overline{E}^{*} = \overline{E}/(1 - \nu^2) \simeq 322.9\,\text{nN/nm}$ is the effective in-plane stretching stiffness (with monolayer elastic modulus $\overline{E}$ and Poisson’s ratio $\nu$ in Table 5), and $D_{\text{m}}$ is the monolayer bending stiffness (Table 5). The bending term in Eq. (30a) uses the second derivative of the layer centerline with respect to its reference coordinate. Its squared magnitude equals $(\lambda_{i,x})^2 + \lambda_i^4 \kappa_i^2$ (with axial stretch $\lambda_i = (1 + 2\varepsilon_i)^{1/2}$), which closely matches the exact squared curvature $\kappa_i^2$ when the stretch stays near unity and varies slowly. For larger local stretches, exact elastica curvature formulations (He et al., 2025) can be substituted directly via automatic differentiation. The total energy of $n$ layers and their $n - 1$ interfaces is

$$\Pi = \sum_{i=1}^{n} \int_0^L U_{\text{intra}}^{(i)}\,\mathrm{d}x + \sum_{i=1}^{n-1} \int_0^L U_{\text{inter}}^{(i,i+1)}\,\mathrm{d}x \tag{31}$$

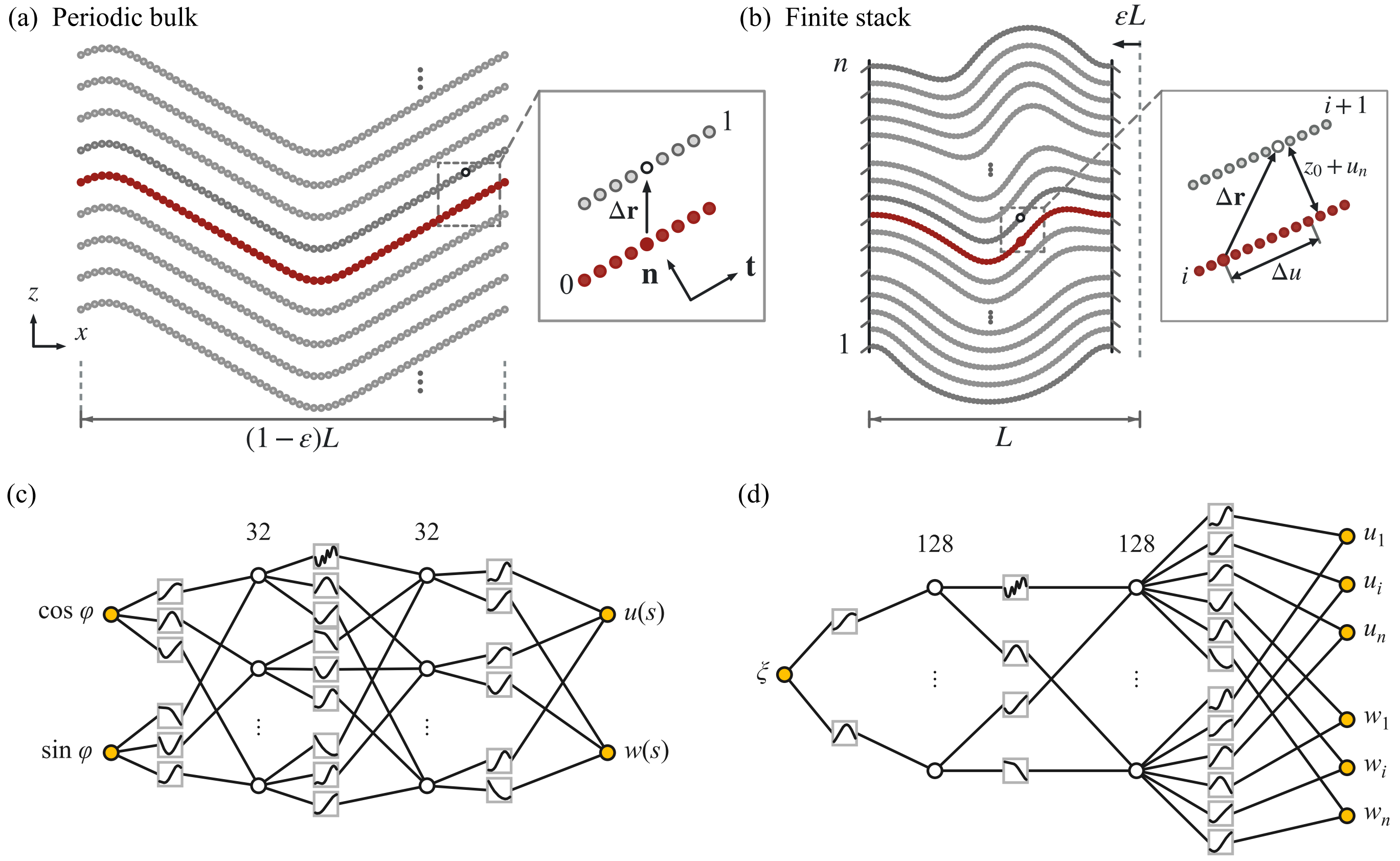

**Fig. 14.** Geometry and sinusoidal KAN architectures for layered van der Waals solids. (a) Periodic bulk and (b) finite $n$-layer stack, where insets define the interlayer separation vector $\Delta\boldsymbol{r}$, slip $\Delta u$, and normal spacing between layers 0 and 1 in (a) and between layers $i$ and $i+1$ in (b). (c) Periodic-bulk network mapping harmonic inputs ($\cos\varphi$, $\sin\varphi$) through two 32-unit hidden layers to the axial and transverse displacements $u(s)$ and $w(s)$ of the representative layer (with reference axial coordinate $s$). (d) Finite-stack network mapping the normalized axial coordinate $\xi = 2x/L - 1$ through two 128-unit hidden layers to the $2n$ displacement outputs of all $n$ layers.

In the finite stack (Fig. 14b), the separation vector $\Delta\boldsymbol{r}_i = (u_{i+1} - u_i, z_0 + w_{i+1} - w_i)$ connects corresponding material points on adjacent layers, and projecting it onto the arithmetic means of the adjacent unit tangents and unit normals (without renormalization) gives the interlayer slip $\Delta u_i = \Delta\boldsymbol{r}_i \cdot (\boldsymbol{t}_i + \boldsymbol{t}_{i+1})/2$ and current normal spacing $z_0 + u_{n,i} = \Delta\boldsymbol{r}_i \cdot (\boldsymbol{n}_i + \boldsymbol{n}_{i+1})/2$, where $\boldsymbol{t}_i$ and $\boldsymbol{n}_i$ are the deformed unit tangent and normal. In the periodic bulk, layer 1 is a vertical translation of layer 0, giving $\Delta\boldsymbol{r} = (0, z_0)$ (Fig. 14a), whose projection along the local tangent drives interlayer slip wherever the layer tilts. For this bulk model, we use $\varepsilon_{\mathrm{m}} = u_{,x} + w_{,x}^2/2$ and bending energy density $D_{\mathrm{m}} w_{,xx}^2/2$. Both models share the normal interface potential

$$U_n(u_n) = \Gamma_0[c_r \rho^{\lambda_r} - c_a \rho^{\lambda_a} + 1] \tag{32}$$

where $\rho = \frac{z_0}{z_0+u_n}$. Here $c_a = \lambda_r/(\lambda_r - \lambda_a)$ and $c_r = \lambda_a/(\lambda_r - \lambda_a)$. The shear contribution depends on spacing and slip through

$$U_1 = \Gamma_1(\beta_v \rho^{10} - \rho^4) \tag{33a}$$

$$f_{\mathrm{shear}} = 1 - \cos\left(\frac{\sqrt{3}G_1\Delta u}{2}\right) \tag{33b}$$

Combining these normal and shear contributions yields the interface energy density $U_{\mathrm{inter}} = U_n + U_1 f_{\mathrm{shear}}$, evaluated for both geometries using the graphene layer and interface parameters in Table 5, where $z_0$ is the equilibrium spacing and the bond length $a_b$ sets $G_1 = 4\pi/(3a_b)$. The modeled domain spans a bulk period of $L = 5.0768\,\text{nm}$ and a finite-stack length of $5.1979\,\text{nm}$.

**Table 5.** Layer and interface parameters of graphene, taken from Table 1 of Liu et al. (2026).

| Parameter | $\overline{E}$ (nN/nm) | $\nu$ | $D_{\mathrm{m}}$ (nN·nm) | $\Gamma_0$ (nN/nm) | $\lambda_r$ | $\lambda_a$ | $z_0$ (nm) | $\Gamma_1$ (nN/nm) | $\beta_v$ | $a_b$ (nm) |
| --- | --- | --- | --- | --- | --- | --- | --- | --- | --- | --- |
| Value | 280.8 | 0.3612 | 0.2435 | 0.6376 | 11.44 | 1.735 | 0.3358 | $7.616 \times 10^{-5}$ | 14.78 | 0.1396 |

For the representative bulk layer (Fig. 14c), the harmonic inputs $\cos\varphi$ and $\sin\varphi$ yield periodic axial and transverse fluctuations, with $\varphi = 2\pi s/L$ and $s$ the same reference axial coordinate written as $x$ in Eqs. (30)–(31). Subtracting their values at $s = 0$ pins both fluctuations at the origin, while adding $-\varepsilon s$ to the axial fluctuation imposes the shortening $\varepsilon L$ over one period. At each prescribed strain, Adam minimizes the energy of one layer and one interface, followed by L-BFGS refinement once both strain and transverse deflection exceed prescribed thresholds.

For a stack of $n$ layers (Fig. 14d), the normalized coordinate $2x/L - 1$ feeds a network with $2n$ outputs and $K = 8$ sine terms per edge (Table B.1). The trial fields $u_i = -\varepsilon x + [x(L - x)/L^2]\hat{u}_i$ and $w_i = [x^2(L - x)^2/L^4]\hat{w}_i$ impose $u_i(0) = 0$, $u_i(L) = -\varepsilon L$ and $w_i = w_{i,x} = 0$ at the clamped ends, where hats denote raw network outputs, and each finite-stack branch is traced incrementally by Adam continuation (with candidate branch screening for the 20-layer stack detailed in Appendix B.3). Finite-element reference paths follow the COMSOL dynamic-relaxation solver of Liu et al. (2026).

### 4.4.2 Post-buckling response of bulk and finite stacks

In the periodic bulk, increasing compression concentrates bending over a progressively narrower fraction of the period (Fig. 15a). With the effective compressive stress $p = (Lz_0)^{-1}(\partial \Pi/\partial \varepsilon)_{\boldsymbol{\Theta}}$ evaluated at fixed network parameters, Buckling-PIKAN and COMSOL dynamic relaxation both capture the abrupt drop in tangent stiffness at buckling onset (Fig. 15b, inset), agreeing within mean and maximum absolute relative pressure differences of 1.02% and 1.11% over strains of 0.003–0.12. Figure 15(b) also includes the molecular dynamics reference of Liu et al. (2026), and Supplementary Note 5 derives the conditional near-onset amplitude scaling. As a post-hoc estimate along the saved bulk path over $0.02 \leq \varepsilon \leq 0.12$ without re-equilibration, the strain derivative of the omitted period-integrated axial bending energy (divided by $L_{z0}$) gives a positive contribution comparable in magnitude to this roughly $1\%$ pressure underprediction.

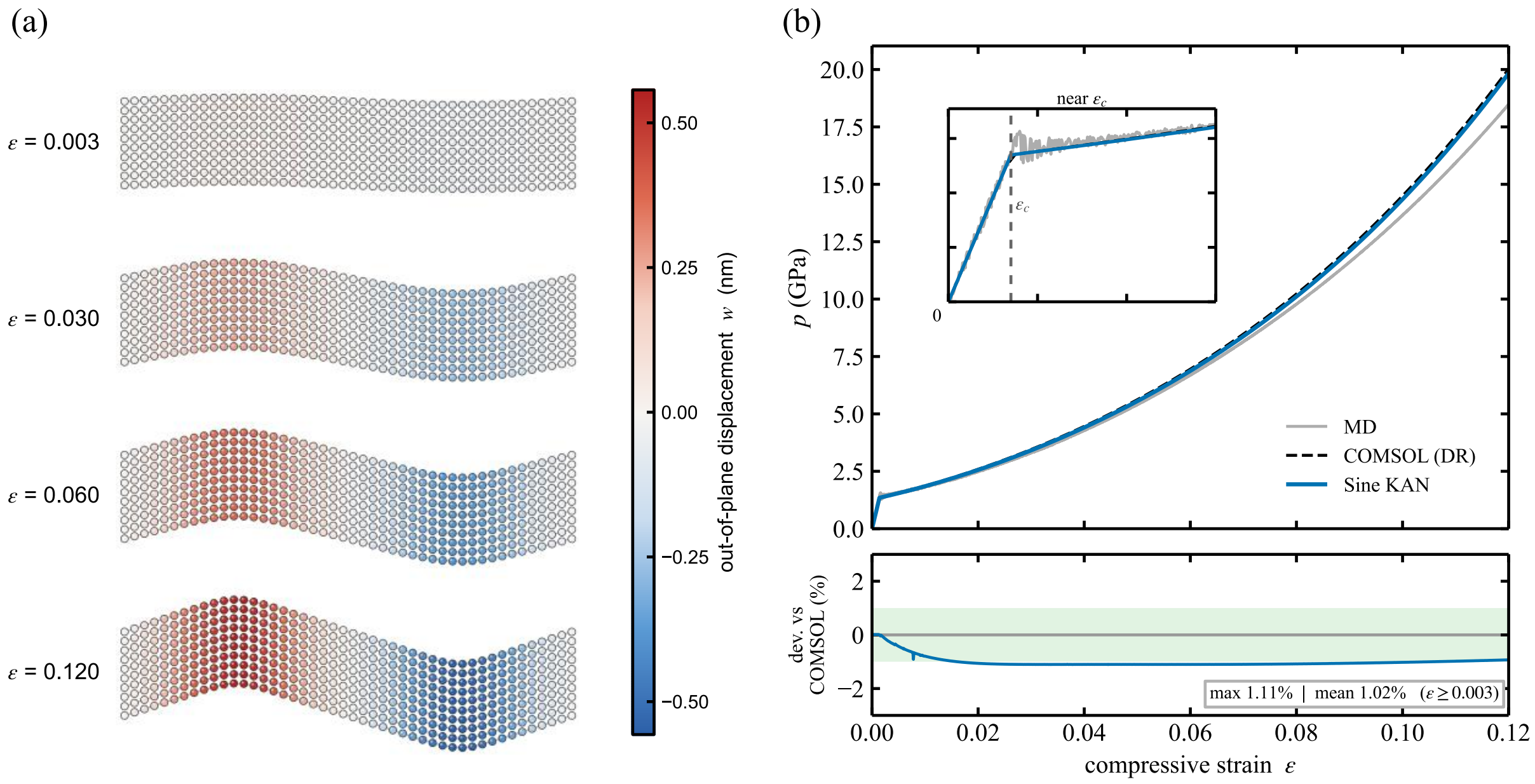

**Fig. 15.** Post-buckling of a periodic van der Waals solid. (a) Phase-aligned transverse deflections plotted against the reference coordinate under increasing compressive strain and repeated vertically for clarity (axes not to equal scale). (b) Effective compressive stress $p$ versus nominal strain $\varepsilon$ compared with COMSOL dynamic relaxation and molecular dynamics (Liu et al., 2026), with near-onset detail (inset) and signed relative deviation from COMSOL (inset summary reports mean and maximum absolute relative deviations).

In finite stacks with free outer surfaces, the post-buckled morphology changes qualitatively with layer number (Fig. 16). The four-layer stack bends collectively as a single arch that narrows smoothly as compressive strain rises from 0.10 to 0.40 (Fig. 16a), matching the GLv dynamic-relaxation reference profiles within vertical RMS differences of 0.0017 and 0.0025 nm evaluated at matched deformed axial coordinates for these two strains and achieving a 0.157% mean absolute relative energy difference over strains of 0.002–0.40 (Fig. 16d).

Increasing the thickness to 20 layers triggers an internal folding transition (Fig. 16b). Because the abrupt energy drop occurs at a slightly shifted strain between the two solvers, the energy difference briefly reaches 20.16% at a strain of 0.1285 (Fig. 16e). The RMS Euclidean distance between profiles sampled at equal normalized arc lengths rises from 0.018 nm at 0.086 to 0.191 nm at 0.15 before dropping back to 0.006 nm at 0.24. Over the final interval of 0.222–0.24, the energy difference stays below 0.502%.

In the 60-layer stack, a rounded interior bend at a strain of 0.10 sharpens into a localized kink by 0.25 (Fig. 16c), with dynamic-relaxation samples along the bottom, middle, and top layers closely tracking the Buckling-PIKAN profiles at strains of 0.15 and 0.20. At $\varepsilon = 0.25$, axial strain extrema remain confined near the clamped outer-layer ends, with $> 98\%$ of sampled strains lying between −7.24% and +1.69%. Across all 251 stations, the mean absolute relative energy difference is 5.16%, dropping to 0.60% over the post-buckled range 0.10–0.25 (Fig. 16f). Isolated large relative deviations near zero strain occur where the reference energy is small. At the stations of largest relative deviation for the 20- and 60-layer stacks, namely $\varepsilon = 0.0001$ and $0.005$, the absolute differences amount to 0.007% and 0.204% of the respective final-state reference energies.

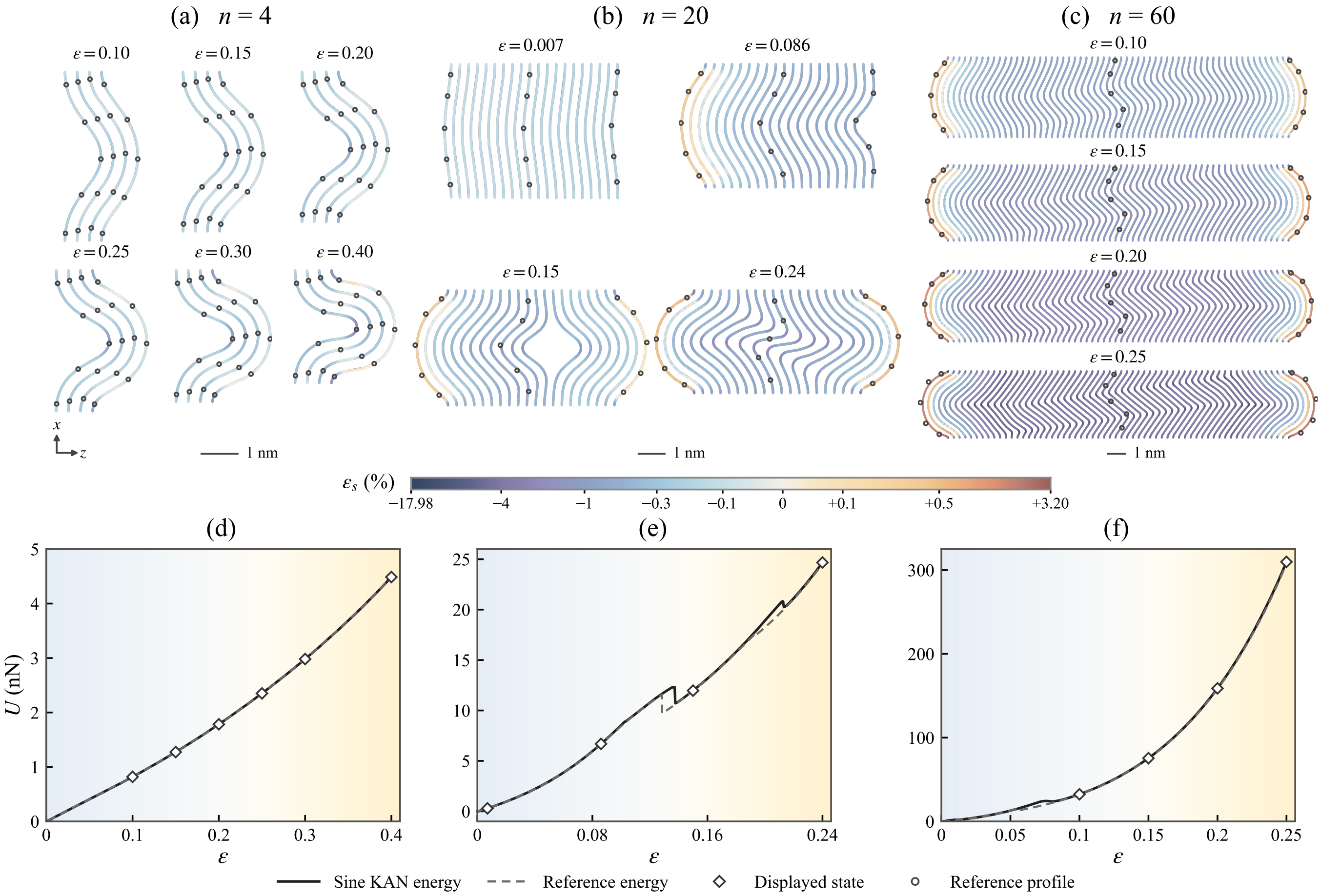

**Fig. 16.** Post-buckling of 4-, 20-, and 60-layer van der Waals stacks. (a–c) Deformed layer profiles colored by the intralayer Green–Lagrange axial strain $\varepsilon_s\ (\%) = 100\varepsilon_i$ from Eq. (30b), with open circles marking dynamic-relaxation reference profiles (scale bars, 1 nm). (d–f) Total energy per unit width (nN) versus nominal compressive strain $\varepsilon$ comparing Sine KAN (solid curves) with the dynamic-relaxation reference (dashed curves), where open diamonds mark the states shown in (a–c).

Figure 17 dissects the localized kink on layer 52 of the 60-layer stack at $\varepsilon = 0.25$, highlighted in red on the left panel of Fig. 17(a), to show how within-edge superposition and inter-layer composition work together inside the trained network. The right panel of Fig. 17(a) plots the normalized deflection $w_{52}/w_{\text{peak}}$ against the deformed axial coordinate when retaining only the first 1, 4, 6, or 8 output-layer sine terms with the SiLU carrier and node biases held fixed. Each partial reconstruction is normalized by the eight-term peak, whereas the open-circle dynamic-relaxation reference is normalized by its own peak. With the hidden layers, SiLU carrier, and biases held fixed, retaining the first 1, 4, 6, and 8 indexed output-layer sine terms progressively recovers 19%, 59%, 79%, and 100% of the full peak deflection (rising from 0.292 to 1.530 nm near 1.95 nm, while the half-height width does not decrease monotonically), bringing the normalized profile into close agreement with the dynamic-relaxation reference even though the full eight-term peak (1.530 nm) lies 7.53% below the dynamic-relaxation peak of 1.654 nm. Figure 17(b) traces how this localized crest emerges across representative units of the forward pathway $\xi \rightarrow \varphi^{(0)} \rightarrow h_7^{(1)} \rightarrow \varphi^{(1)} \rightarrow h_{70}^{(2)} \rightarrow \varphi^{(2)} \rightarrow \widehat{w}_{52} \rightarrow s_w(x) \rightarrow w_{52}$, with vertical dashed lines and open circles marking the kink center at $x/L = 0.5$. From left to right, the normalized coordinate $\xi$ passes through the input edge layer $\varphi^{(0)}$ and $\tanh$ activation to produce a smooth, monotonic transition in a representative first-hidden-layer unit $h_7^{(1)}$. The second layer $\varphi^{(1)}$ composes the first-layer state vector $\boldsymbol{h}^{(1)}$ into a steep, step-like switch around $x/L = 0.5$ in a representative second-layer unit $h_{70}^{(2)}$. The output edges $\varphi^{(2)}$ then combine $\boldsymbol{h}^{(2)}$ into the raw network output $\widehat{w}_{52}$, which forms a local central peak at $x/L = 0.5$ flanked by larger near-boundary values. Multiplying by the hard clamping factor $s_w(x)$ at the $\times$ block suppresses those boundary flanks and yields the sharp kinked deflection profile $w_{52}$.

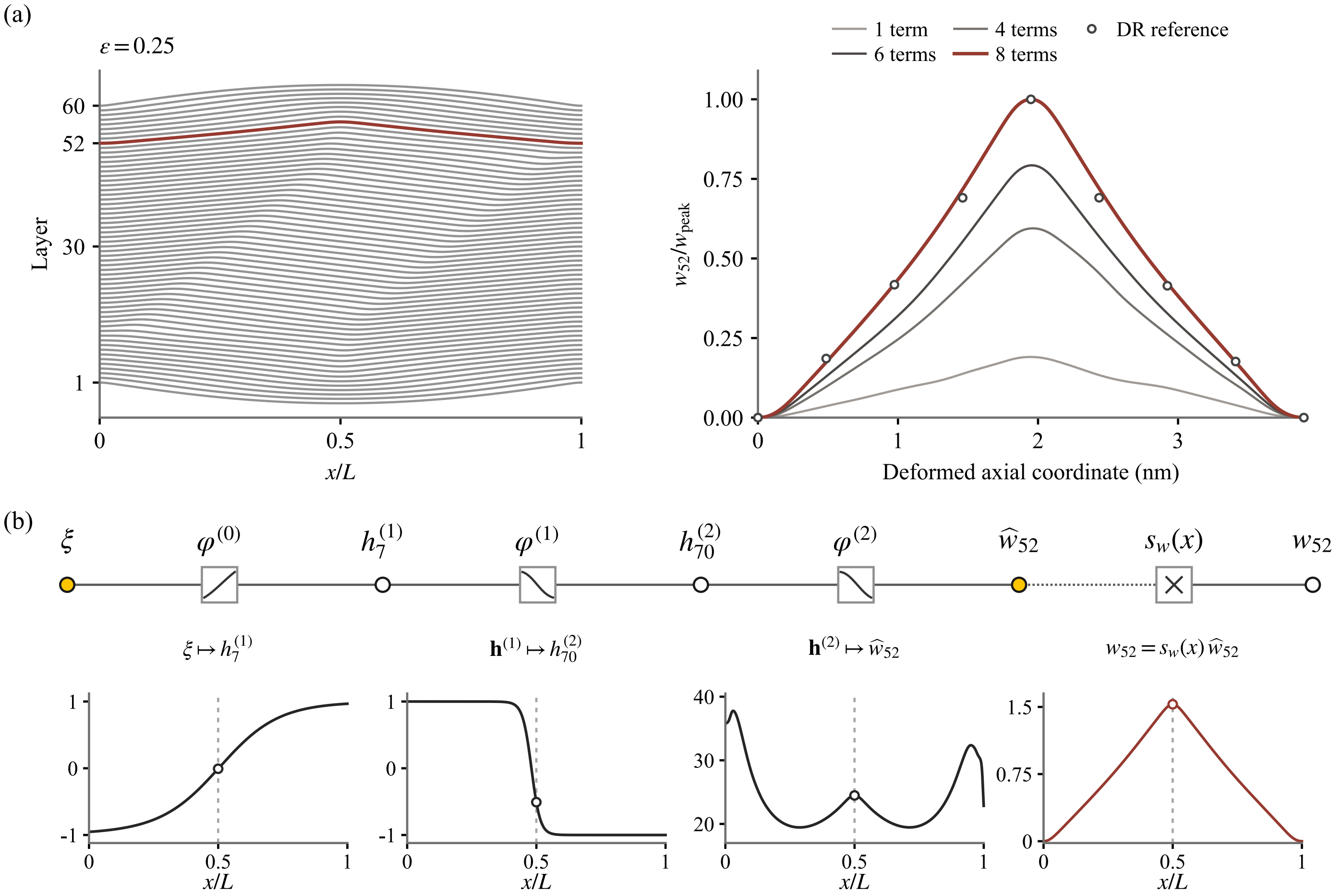

**Fig. 17.** Localized kink in a 60-layer van der Waals stack at $\varepsilon = 0.25$. (a) Layer 52 (red) and reconstructions with 1, 4, 6, and 8 output-layer sine terms, keeping the SiLU and bias contributions fixed. All reconstructions are normalized by the eight-term peak, and the dynamic relaxation (DR) reference by its own peak. (b) Representative hidden-layer responses, raw network output, and boundary-constrained deflection $w_{52}$ (nm).

## 5. Discussion

Nonlinear post-buckling is inherently a spectral-evolution problem: smooth global modes govern initial bifurcation, whereas further loading drives harmonic coupling, mode distortion, and localized folds or kink bands. Parameterizing univariate sinusoidal KAN edges (Liu et al., 2025b; Reinhardt et al., 2025) with trainable layer-shared frequencies and phases equips the variational trial space with an adaptive oscillatory basis, uniting the spectral compactness of classical Ritz and Fourier expansions with the nonlinear flexibility of neural fields while avoiding the higher-order load overshoots of standard MLPs (Section 3.3). The beam benchmarks further establish a general design principle for physics-informed mechanics: basis performance cannot be separated from kinematic boundary enforcement and coordinate encoding. Quartic clamping imposes steep near-boundary demands on the boundary-factored field that favor Chebyshev polynomials (Mason and Handscomb, 2003), whereas supplying target harmonics on periodic branches compresses differences among architectures. Across boundary classes and mode orders, trainable sinusoidal edges deliver the most consistent performance (the only tested architecture keeping group mean load errors at or below 0.25% with tight seed-to-seed scatter across all six repeated ensembles near onset, Table 2 and Supplementary Table S1), transferring directly to the two- and three-dimensional instabilities in Section 4, including the localized 60-layer kink in Fig. 17.

Beyond benchmark accuracy, formulating post-buckling directly through total potential energy establishes Buckling-PIKAN as a unified modeling framework for coupled nonlinear instabilities whose physics falls outside standard structural elements. Because this variational workflow accommodates analytical spatial derivatives of the infinitely differentiable sinusoidal trial field, spectral grid derivatives, and discrete surface-energy operators alike, curvature-dependent bending energies, nonlinear elastic foundations, and atomistically calibrated interfacial potentials all enter a single scalar objective minimized via automatic differentiation with respect to the network parameters (Baydin et al., 2018), reusing one solver architecture across coupled instabilities without recasting each problem into custom strong-form differential equations. This modularity is clearest in the layered van der Waals crystals of Section 4.4: once Eqs. (30)–(33) are defined, scaling from 4 to 20 and 60 layers retains the same input, hidden layers, edge basis, and variational workflow, expanding only the output layer across 3, 19, and 59 coupled normal-and-slip interfaces (Fig. 14d and Table B.1) while adjusting axial sampling and continuation controls to each stack. Optimizing the complete energy functional also reveals internal mechanics hidden in global load curves: in compressed square plates at $|w_{\mathrm{c}}|/h = 2$, nearly identical normalized edge-load sums conceal distinct bending-energy shares (51.2% uniaxial versus 66.2% equibiaxial) and membrane-stress redistributions (Figs. 7, 8, and Supplementary Fig. S14a), while in supported films the same variational principle captures spot, stripe, and labyrinth pattern selection and characteristic scales (Section 4.2).

Rigorous large-deformation modeling also requires checking kinematic admissibility, discrete energy formulations, and branch controls alongside the neural trial field. In strongly bent vdW stacks, positive $1 + u_{i,x}$ prevents axial fold-back of individual layers, while non-interpenetration must still be verified geometrically rather than inferred from energy agreement alone (Bai et al., 2025). Across all 102 recorded continuation states of the 4-, 20-, and 60-layer stacks, the discrete axial secant slope along the saved layer centerlines remains positive (minimum $0.0988$), and minimum normal and vertical spacings of about $0.25\,\mathrm{nm}$ and $0.31\,\mathrm{nm}$ confirm separated layer centerlines across the recorded states. For the $n_\theta = 12$ cylindrical shell, Eq. (B.2) compares adjacent normal jumps in a fixed global frame, and re-evaluating all 62 recorded states along the Fig. 13 path at fixed nodal positions with co-rotated reference normals shifts the total energy by at most $0.259\%$ (Appendix B.4 and Supplementary Note 4). Quantifying any path or turning-point shift under frame-indifferent bending requires re-optimizing with a rotation-invariant bending energy. Traversing unstable or higher-order post-critical paths likewise relies on explicit branch control, whether through prescribed imperfections, lower-mode projection for higher-order beams, or the two-level half-shell amplitude continuation in Eqs. (29a)–(29b) along the $n_\theta = 12$ snap-back branch, reflecting the imperfection sensitivity and stability barriers of thin shells (Hutchinson, 2016; Virot et al., 2017; Hutchinson and Thompson, 2018). Although this combined continuation reproduces the Abaqus modified Riks load–shortening paths and the post-buckled diamond dimple field at $\delta = 0.43\,\mathrm{mm}$ along the targeted branch (Fig. 13, Supplementary Fig. S15, and Supplementary Note 4), driving the net constraint reaction toward zero along the fold certifies neither unconstrained nodal equilibrium nor physical stability, which requires a posteriori residual audits and formal second-variation or linear stability analysis over admissible perturbations (Shahab and Susanto, 2024).

Advancing energy-based neural solvers into general computational solid mechanics points to three priorities. First, spatial quadrature convergence must be checked independently of network width (fixed-field film residuals change by less than $6.4 \times 10^{-14}$ upon grid doubling in Supplementary Table S4, though full re-optimization on refined grids is needed to confirm solver convergence), with adaptive quadrature naturally concentrating resolution near emerging folds and kinks (Liu et al., 2023). Fair speed comparisons against mature finite-element solvers likewise require matched accuracy on identical hardware (Grossmann et al., 2024; McGreivy and Hakim, 2024). Second, controlled comparisons (Shukla et al., 2024) are needed against properly initialized sinusoidal representation networks (SIRENs) using periodic node activations (Sitzmann et al., 2020), Fourier-feature MLPs (Tancik et al., 2020; Wang et al., 2021), and frozen-frequency Sine KAN variants. Such benchmarks will help assess the relative roles of periodic input features, trainable frequencies, and edge- versus node-based representations. Third, combining rotation-invariant shell energies, explicit contact constraints, and linear stability diagnostics (Hutchinson and Thompson, 2018; Hilburger, 2020) with the end-to-end differentiability of Buckling-PIKAN opens direct routes to inverse post-buckling design along smooth branches, imperfection-sensitivity mapping, and coupled multiphysics or dissipative instabilities.

## 6. Conclusions

We have developed Buckling-PIKAN, an energy-based physics-informed Kolmogorov–Arnold network that combines trainable sinusoidal edge functions, hard kinematic boundary constraints, potential-energy minimization, and incremental continuation for nonlinear post-buckling analysis. Across simply supported, clamped, and periodic Euler–Bernoulli beams, Sine KAN detects first-mode buckling onset at the first supercritical step ($\Delta t = 0.00625$) in all 45 runs, matches representative fifth- and eighth-order simply supported loads within 0.10% over $1 \leq t \leq 1.25$ (whereas the MLP overshoots by up to 7.64% and 15.92%), and keeps group mean load errors at or below 0.25% across all six first- and fifth-mode 15-seed ensembles near onset. With the same sinusoidal edge formulation, Buckling-PIKAN accurately resolves load redistribution and internal energy partitioning in compressed square plates, spot, stripe, and labyrinth wrinkle morphologies in supported films, axisymmetric bulging and twelve-wave diamond snap-back in cylindrical shells, and thickness-dependent arching, folding, and kink localization in layered van der Waals solids. Trainable sinusoidal KANs thus offer a versatile, differentiable variational approach to nonlinear post-buckling across thin structures and layered crystals, with formal stability analysis, adaptive quadrature, and contact or dissipative mechanics remaining natural next steps.

## CRediT Authorship Contribution Statement

**Fanbo Gao**: Methodology, Software, Validation, Formal analysis, Investigation, Writing – original draft, Visualization. **Huichao Liu**: Methodology, Validation, Investigation, Writing – review & editing. **Yilun Liu**: Methodology, Validation, Investigation, Writing – review & editing, Funding acquisition. **Yan Chen**: Conceptualization, Methodology, Resources, Writing – review & editing, Supervision, Project administration, Funding acquisition.

## Declaration of Competing Interest

The authors declare that they have no known competing financial interests or personal relationships that could have appeared to influence the work reported in this paper.

## Data availability

The codes and datasets supporting the findings of this study are available from the corresponding author upon reasonable request and will be made publicly available upon publication.

## Acknowledgments

The authors acknowledge the financial support from National Key Projects for Research and Development of China (Grant No. 2024YFA1209801), the National Natural Science Foundation of China (Grant No. 12302140), Science and Technology Agency of Shaanxi Province (Grant No. 2025YXYC012), China Postdoctoral Science Foundation (Grant Nos. 2023M732794, 2025T180517), and Postdoctoral Fellowship Program (Grade B) of China Postdoctoral Science Foundation (Grant No. GZB20230575).

## Appendix A. Euler-beam benchmark settings and references

### A.1 Network configurations

Layer widths in Table A.1 include the input and output layers. For nonperiodic beams the usual input is $2x/L - 1 \in [-1,1]$, while the first-mode B-spline and Chebyshev KANs use $x/L \in [0,1]$. Both pass the sum of the incoming edge values and the node bias to the next layer without a tanh transformation or output clipping. For the first mode, the B-spline KAN retains the linear term in Eq. (9a) and uses $G = 30$ for nonperiodic beams and $G = 5$ for periodic beams. For the higher modes, the hidden layer has 10 units and $G = 8$. Omitting the linear term gives 342 trainable parameters for nonperiodic beams and 452 for periodic beams (Table A.1).

**Table A.1.** Network configurations and trainable parameter counts for the Euler-beam benchmarks.

| Boundary | Network | Layer widths | Activation or basis setting | Parameters |
| --- | --- | --- | --- | --- |
| **First mode** | | | | |
| SS / C | MLP | $[1, 16, 16, 2]$ | SiLU | 338 |
| SS / C | Sine KAN | $[1, 16, 2]$ | $K = 5$ | 326 |
| SS / C | B-spline KAN | $[1, 3, 2]$ | $G = 30, p = 3$; linear term retained | 311 |
| SS / C | Chebyshev KAN | $[1, 10, 2]$ | $K_{\mathrm{C}} = 8$; linear term retained | 312 |
| P | MLP | $[2, 18, 18, 2]$ | SiLU | 434 |
| P | Sine KAN | $[2, 16, 2]$ | $K = 5$ | 422 |
| P | B-spline KAN | $[2, 8, 2]$ | $G = 5, p = 3$; linear term retained | 298 |
| P | Chebyshev KAN | $[2, 10, 2]$ | $K_{\mathrm{C}} = 8$; linear term retained | 412 |
| **Fifth and eighth modes** | | | | |
| SS / C | MLP | $[1, 16, 16, 2]$ | SiLU | 338 |
| SS / C | Sine KAN | $[1, 16, 2]$ | $K = 5$ | 326 |
| SS / C | B-spline KAN | $[1, 10, 2]$ | $G = 8, p = 3$; no linear term | 342 |
| SS / C | Chebyshev KAN | $[1, 10, 2]$ | $K_{\mathrm{C}} = 8$; linear term retained | 312 |
| P | MLP | $[2, 16, 16, 2]$ | SiLU | 354 |
| P | Sine KAN | $[2, 16, 2]$ | $K = 5$ | 422 |
| P | B-spline KAN | $[2, 10, 2]$ | $G = 8, p = 3$; no linear term | 452 |
| P | Chebyshev KAN | $[2, 10, 2]$ | $K_{\mathrm{C}} = 8$; linear term retained | 412 |

SS, C, and P denote simply supported, clamped, and periodic ends. $K$ counts sine terms per edge. For B-splines, $G$ uniform grid intervals and spline degree $p = 3$ give $G + p$ basis functions per edge. Chebyshev degree $K_{\mathrm{C}} = 8$ gives nine terms, including the constant term.

### A.2 Finite-element references

For branch $m$, the critical strain used in Eq. (16a) is

$$\varepsilon_{\mathrm{c}}^{(m)} = \frac{I}{A}\left(\frac{\beta_m}{L}\right)^2 \tag{A.1}$$

where $\beta_m = m\pi$ for simply supported beams and $\beta_m = 2m\pi$ for symmetric clamped or periodic branches. Thus, the critical load reads $P_{\mathrm{c}}^{(m)} = EA\varepsilon_{\mathrm{c}}^{(m)}$. The finite-element reference (implemented in MATLAB) solves the same von Kármán beam model on the prescribed branch. The first-mode calculations use 240 elements over the full span for simple supports and periodic ends (with fixed phase on the periodic branch), and over a half-span for clamped ends. Mesh refinement from 120 to 240 elements per segment changes the higher-order reference loads by at most approximately $1.34 \times 10^{-4}\%$ over $1 \leq t \leq 5$.

### A.3 Loading and optimization

The 24 higher-order paths in Fig. 5 and Supplementary Fig. S10 each begin with an optimized zero-load state using 180 or 540 Adam steps, with L-BFGS applied where needed to satisfy the zero-reaction check, followed by 139 positive loading stations solved with stage-wise Adam and L-BFGS refinement (up to 10 inner iterations per station) at designated stations in $0.9 < t \leq 1.2$, starting from 1,000 symmetry-breaking Adam steps at perturbation amplitude $10^{-5}$, with the Sine KAN frequency parameter group using the base learning rate. Supplementary Table S3 lists the corresponding stage-wise base Adam settings. The clamped and periodic eighth-order runs use three times the listed step bounds and 0.03 times the listed relative tolerances for all four architectures. Each run uses 1,000 spatial points.

All first-mode benchmarks share a 230-station strain grid split into four segments of 12, 48, 80, and 90 stations across $t = 0.9$, $1.2$, and $5$ up to $\varepsilon = 0.01$. Sine KAN, the MLP, and all periodic runs use 1,000 spatial points, whereas nonperiodic B-spline and Chebyshev KANs train on the 801-point reference grid. The first-mode imperfection is $w_0 = 0$, and each run begins at $\varepsilon = 0$ with 1,000 Adam steps of noise pretraining at amplitude $10^{-5}$. For simply supported and clamped beams, the minimum/maximum Adam step counts in the four segments are 80/180, 360/900, 180/520, and 120/320. The corresponding learning rates are $10^{-3}$, $2 \times 10^{-4}$, $5 \times 10^{-4}$, and $5 \times 10^{-4}$, and the relative energy tolerances are $5 \times 10^{-5}$, $2 \times 10^{-5}$, $2 \times 10^{-5}$, and $10^{-5}$. At the final 89 stations ($\varepsilon > 5\varepsilon_c$), these runs use up to 10 internal L-BFGS iterations with a learning rate of 0.5, a strong-Wolfe line search and rollback if the energy increases. In contrast, periodic first-mode runs use fixed-step Adam (180, 900, 520, and 330 steps) without L-BFGS. On simply supported beams, the representative MLP path in Fig. 4(a) and Supplementary Fig. S4(a) uses the 230-station nonperiodic protocol with L-BFGS refinement over the final 89 stations and belongs to the 15-seed ensemble (Tables 1–2 and Supplementary Table S1). In Table 1, first-mode onset is defined as the first of three consecutive loading stations at which the deflection amplitude (maximum absolute deflection for nonperiodic beams, half the peak-to-peak value for periodic beams) reaches $\max(0.01\,\mathrm{nm}, 5A_{\mathrm{base}})$, where $A_{\mathrm{base}}$ is the median amplitude over the first five positive loading stations.

For the higher modes, the prescribed imperfection has peak amplitude $A_0 = 0.001\,\mathrm{nm}$ for simply supported and periodic beams and $2A_0 = 0.002\,\mathrm{nm}$ for clamped beams. On nonperiodic branches with $m > 1$, lower modes are projected out on a uniform 512-point grid: for simple supports, lower sine modes $\sin(m'\pi x/L)$ ($m' = 1, \ldots, m - 1$) are suppressed for all four architectures by subtracting twice the discrete mean of $w \sin(m'\pi x/L)$ times the corresponding sine mode on a 512-point grid including both endpoints. Clamped ends apply the slope inner product $\langle w', \varphi_k' \rangle$ to all $2(m - 1)$ symmetric and antisymmetric lower eigenmodes. Both nonperiodic cases use the unit-weight gauge penalty $\sum_k c_k^2$, while the periodic input excludes lower harmonics by construction.

### A.4 Load-error measures

At each recorded strain with a nonzero reference load, the absolute relative load error (%) is

$$e_{P,i} = 100 \left| \frac{P_i - P_{\text{FEM}}(\varepsilon_i)}{P_{\text{FEM}}(\varepsilon_i)} \right| \tag{A.2}$$

The FEM load is interpolated at the same strain within the reference range. Tables 3 and 4 report the mean or maximum of the pointwise errors over the stated loading interval. For repeated initializations, Table 2 and Supplementary Table S1 report the mean and sample standard deviation of the run means.

## Appendix B. Structural case studies and implementation details

### B.1 Numerical settings for the structural case studies

**Table B.1.** Sinusoidal KAN layer widths, sine components per edge ($K$), trainable parameter counts (including one additional trainable uniform-deflection offset for the film–substrate model), and spatial discretizations for the Section 4 case studies.

| Case | Layer widths | $K$ | Parameters | Spatial discretization |
| --- | --- | --- | --- | --- |
| Isotropic plate | $6 \times [1,30,30,16]$ | 10 | 93,876 | Area: $24^2$ / $40^2$ / $64^2$ Gauss points<br>Edge: 64 Gauss points |
| Film–substrate | [8, 48, 48, 48, 1] | 10 | 55,666 | Periodic grid: $264^2$ to $352^2$ points |
| Axisymmetric shell | [1, 64, 64, 2] | 8 | 38,770 | 320 Gauss–Legendre points |
| Shell, $n_\theta = 12$ | [62, 32, 32, 3] | 8 | 28,051 | $400 \times 80$ surface grid |
| vdW bulk | [2, 32, 32, 2] | 8 | 10,482 | 2,000 axial points |
| vdW finite stacks | $[1, 128, 128, 2n]$ | 8 | 158,136 / 195,032 / 287,272 ($n = 4$, 20, 60) | 300–500 axial points |

### B.2 Network initialization and numerical precision

The implementations use PyTorch (Paszke et al., 2019). In the default sine-edge layer of Section 2, a layer with $d$ input features and $K$ sine components initializes the shared frequencies as $\omega_k \sim \mathcal{N}(0,1)$, the phases and node biases at zero, and the edge coefficients as $\tilde{c}_{ji,k} \sim \mathcal{N}(0,1/(dK))$ (where the second argument denotes the variance). Carrier weights use the PyTorch Kaiming-uniform initializer (He et al., 2015), with its default setting here giving $w_{ji}^{\text{base}} \sim \mathcal{U}[-d^{-1/2}, d^{-1/2}]$. Here the raw trainable edge coefficients and carrier weights map to the frequency-scaled effective coefficients $c_{ji,k}$ and carrier weights $a_{ji}$ in Eq. (5b). These rules specify initial parameter scales and do not prescribe a physical wavelength. In the representative fifth- and eighth-mode beam calculations of Fig. 5, Table 4, and Supplementary Fig. S10, the trainable frequencies in both Sine KAN layers were sampled from $\mathcal{U}(0,10)$ across all three boundary conditions. In the supported-film calculations of Section 4.2, the initial frequencies were scaled by a factor of 5, giving $\omega_k \sim \mathcal{N}(0,25)$. The other KANs used randomly initialized expansion coefficients, and the SiLU MLP used the default initialization of its linear layers. Coordinates, parameters, and field energies are evaluated in double precision. The case-specific schedules use Adam (Kingma and Ba, 2015) and, where specified, L-BFGS (Liu and Nocedal, 1989). Supplementary Table S1 reports the repeated-initialization statistics.

### B.3 Perturbations and initialization for post-buckling analysis

In the higher-mode Euler beam calculations, the imposed imperfection follows the target mode and boundary conditions (first-mode runs use $w_0 = 0$). In the plate trial field, a fixed first-mode transverse offset of amplitude $10^{-4}h$ and an initial directional fit precede load continuation, whereas the Abaqus plate reference starts from a mesh with a (1,1) geometric imperfection of amplitude $0.01h$. For the axisymmetric short shell, the reference imperfection follows a single axial half-wave of amplitude 0.05 times the shell thickness, whereas the twelve-wave long shell starts from an imperfect reference midsurface. In the periodic van der Waals bulk and the 4- and 20-layer stacks, small random targets initialize the transverse deflection at zero strain. Along the 20-layer continuation path, perturbed candidates are additionally relaxed at selected stations, and the solver switches to the lowest-energy candidate only if it reduces the current energy by more than 0.05%. For reductions exceeding 1%, both branches are advanced over the next few increments and the switch is accepted only if the candidate’s cumulative energy does not exceed that of the current branch. The 60-layer stack initializes at zero strain via 1,000 Adam steps at a learning rate of $10^{-3}$ fitting Gaussian transverse noise of standard deviation $10^{-5}$ nm, followed by sequential continuation with $\Delta\varepsilon = 0.001$ and 500 Adam steps per station at a learning rate of $10^{-5}$ (Table B.1).

### B.4 Cylindrical-shell parameterization, discrete energy, and reference finite elements

For the non-axisymmetric $n_\theta = 12$ cylinder in Section 4.3.1, the 62 fixed input features of the shared Sine KAN (Fig. 11c and Table B.1) combine 48 circumferential harmonic features $\cos(n_\theta\theta)$ and $\sin(n_\theta\theta)$ ($n_\theta = 1, \ldots, 24$) with 14 axial features written in the normalized axial coordinate $s = x/L$: two smooth polynomials ($s$ and $s^2$), eight axial sine functions $\sin(k\pi s)$ ($k = 1, \ldots, 8$) spanning the four-half-wave imperfection and higher axial harmonics, and four exponentially decaying boundary-layer terms near the two restrained ends, $\exp(-x/\ell_{\mathrm{b}})$, $(x/\ell_{\mathrm{b}})\exp(-x/\ell_{\mathrm{b}})$, $\exp(-(L-x)/\ell_{\mathrm{b}})$, and $((L-x)/\ell_{\mathrm{b}})\exp(-(L-x)/\ell_{\mathrm{b}})$, based on the classical thin-shell bending scale $\ell_{\mathrm{b}} = \sqrt{Rt}$. The trainable sinusoidal edge functions of the two 32-unit hidden layers couple these axial and circumferential features nonlinearly so that wave amplitude, phase, and dimple shape can vary along the cylinder.

On the $400 \times 80$ imperfect reference mesh defined in Section 4.3.1 [Eq. (23b)], interior nodal displacements $(u_r, u_\theta, u_x)$ on rings 1–79 are given either directly by the Sine KAN outputs or by the half-shell radial rescaling of Eq. (29a), while end rings 0 and 80 satisfy Eqs. (27a)–(27b) without penalty terms for the amplitude constraint. Because $H_{\mathrm{l}}$ and $H_{\mathrm{u}}$ contain equal node counts ($N_h = 15{,}600$ each), their combined 78-ring off-midspan RMS $\sqrt{\frac{{a_{\mathrm{l}}}^2 + {a_{\mathrm{u}}}^2}{2}}$ reduces identically to $a^*$ whenever $a_{\mathrm{l}} = a_{\mathrm{u}} = a^*$, differing from the 79-ring interior RMS only through the single midspan ring (Supplementary Note 4). Prescribing a common RMS across three or four axial zones is avoided because the post-buckling profile is axially non-uniform between the restrained ends and the interior. Partitioning the same 78 off-midspan rings into three equal-count 26-ring zones (rings 1–26, rings 27–39 together with 41–53, and rings 54–79) yields middle-to-end RMS ratios of 1.56–1.96 (baseline mesh) and 1.57–1.97 (refined mesh) along the unconstrained Abaqus modified Riks paths matched to the 15 amplitude-controlled stations, closely matching the 1.57–1.98 range of Buckling-PIKAN (Supplementary Note 4). The four-zone check in Supplementary Note 4 likewise shows larger interior amplitudes. Equal targets on these partitions would conflict with the axial profile of this branch, although multi-zone partitions with distinct targets or additional continuation controls remain possible in principle.

At each node $a$ with imperfect initial position $\boldsymbol{X}_a^0$ and perfect-cylinder azimuth $\theta_a$, converting $(u_r, u_\theta, u_x)$ into Cartesian displacement components and adding them to $\boldsymbol{X}_a^0$ gives the current nodal position $\boldsymbol{x}_a$. From the four corner nodes of each quadrilateral, bilinear center tangents define the $2 \times 2$ covariant reference and current surface metric matrices $\boldsymbol{G}$ and $\boldsymbol{g}$ (Supplementary Note 4), yielding the mixed membrane strain $\boldsymbol{M} = \frac{1}{2}\boldsymbol{G}^{-1}(\boldsymbol{g} - \boldsymbol{G})$. Discretizing a nonlinear Koiter-type shell membrane energy (Koiter, 1966; Cirak and Ortiz, 2001) with element reference areas $A_e$ and shell thickness $t$ gives the membrane energy

$$U_m = \sum_e A_e \, t \left[ \frac{\lambda_{\text{ps}}}{2} (\text{tr}\boldsymbol{M})^2 + \mu \text{tr}(\boldsymbol{M}^2) \right] \tag{B.1}$$

where $\lambda_{\text{ps}} = E\nu/(1 - \nu^2)$ and $\mu = E/[2(1 + \nu)]$ represent the plane-stress first Lamé parameter and shear modulus, respectively. Related approaches include hinge-based discrete shell models (Grinspun et al., 2003) and energy-based neural shell models (Bastek and Kochmann, 2023). Here we evaluate the bending contribution at each interior edge $i \in \mathcal{I}$ joining elements $p$ and $q$, which have unit normals $\boldsymbol{N}_p, \boldsymbol{N}_q$ in the reference configuration and $\boldsymbol{n}_p, \boldsymbol{n}_q$ in the current configuration, using the difference in unit-normal jumps evaluated in the fixed global frame. With reference edge length $\ell_i$ and reference center-to-center distance $d_i$, the implemented bending energy is

$$U_b = \frac{D}{2} \sum_{i \in \mathcal{I}} \frac{\ell_i}{d_i} \left\| (\boldsymbol{n}_p - \boldsymbol{n}_q) - (\boldsymbol{N}_p - \boldsymbol{N}_q) \right\|^2 \tag{B.2}$$

where $D = Et^3/[12(1 - \nu^2)]$ represents the shell bending stiffness. The boundary term $U_c$ penalizes rotations of the end-element normals relative to their reference directions (Supplementary Note 4), giving the total discrete potential energy $\Pi = U_m + U_b + U_c$ [Eq. (28)].

Treating $a_{\text{l}}$ and $a_{\text{u}}$ as independent scalar inputs when differentiating $\Pi$ at fixed $\boldsymbol{\Theta}$ yields the axial reaction $P = \partial\Pi/\partial\delta$ and the generalized constraint forces $\lambda_h = \partial\Pi/\partial a_h$ ($h \in \{\text{l}, \text{u}\}$, defined below Eq. (29b)). Introducing the symmetric and antisymmetric amplitude coordinates $a_{\pm} = (a_{\text{l}} \pm a_{\text{u}})/2$, the differential of the rescaled potential energy at fixed $\boldsymbol{\Theta}$ is

$$\text{d}\Pi|_{\boldsymbol{\Theta}} = P \, \text{d}\delta + (\lambda_{\text{l}} + \lambda_{\text{u}}) \, \text{d}a_+ + (\lambda_{\text{l}} - \lambda_{\text{u}}) \, \text{d}a_- \tag{B.3}$$

Along the equal-amplitude constraint $a_- = 0$, we have $\text{d}a_- = 0$ and $\text{d}a_+ = \text{d}a^*$, so at fixed $\boldsymbol{\Theta}$ and $\delta$ the incremental energy change reduces to $(\lambda_{\text{l}} + \lambda_{\text{u}}) \, \text{d}a^*$ while the difference coordinate performs no incremental work. On a differentiable branch of inner local minimizers ($\nabla_{\boldsymbol{\Theta}} \Pi = \mathbf{0}$ with a positive-semidefinite Hessian), the envelope theorem identifies the derivatives of the minimized energy with respect to $\delta$, $a_{\text{l}}$, and $a_{\text{u}}$ with these fixed-$\boldsymbol{\Theta}$ derivatives. In computation, $P$, $\lambda_{\text{l}}$, and $\lambda_{\text{u}}$ are evaluated directly at the selected inner-loop state. Because updating $\delta$ at $a_- = 0$ targets only the symmetric reaction $\lambda_{\text{l}} + \lambda_{\text{u}}$, the antisymmetric reaction $\lambda_{\text{l}} - \lambda_{\text{u}}$ and the unconstrained nodal force residual over all 94,801 free physical degrees of freedom are monitored a posteriori along the computed path (Section 4.3.2 and Supplementary Note 4), while equilibrium stability along the fold requires separate second-variation analysis.

In the Abaqus/Standard 2024 reference models of Section 4.3.1, the short-shell meridian is discretized with 60 two-node linear axisymmetric shell elements (SAX1) with the sinusoidal imperfection built into the nodal coordinates and solved under geometrically nonlinear static displacement control with small artificial stabilization. For the longer shell, both end rings of the $400 \times 80$ and $800 \times 160$ meshes are tied as rigid bodies to reference nodes carrying the end conditions in Section 4.3.1. On each perfect mesh, the first linear buckling mode is extracted independently with four-node general-purpose reduced-integration shell elements (S4R) to construct Eq. (23b), with Buckling-PIKAN adopting the baseline imperfect midsurface. Each imperfect cylinder is then analyzed with four-node reduced-integration thin-shell elements with hourglass control and five active degrees of freedom at smooth shell nodes (S4R5) through geometrically nonlinear static pre-compression followed by modified Riks arc-length continuation (full step and integration settings in Supplementary Note 4).

The discrete bending energy in Eq. (B.2) involves two modeling approximations. First, because Eq. (B.2) compares adjacent element unit normals in the fixed global frame, finite rigid rotations of a curved reference surface can affect $U_b$. Second, in the small-deflection, refined flat orthogonal-grid limit, Eq. (B.2) approaches $\frac{D}{2}\iint(\kappa_{11}^2 + 2\kappa_{12}^2 + \kappa_{22}^2)\,\mathrm{d}A$ without the Poisson-ratio Gaussian-curvature term $D\nu(\kappa_{11}\kappa_{22} - \kappa_{12}^2)$ of classical Kirchhoff–Love bending energy. Across all 62 continuation states along the Fig. 13 shell path, the upper-ring axial rotation remains below $6.5 \times 10^{-5}°$, local element rotations reach $11.42°$, and co-rotating the reference normals at fixed nodal positions shifts $U_b$ and $\Pi$ by at most $0.439\%$ and $0.259\%$, respectively (Supplementary Note 4; see Section 5 regarding re-optimization with rotation-invariant bending energies). Together with the close agreement against the baseline and refined Abaqus modified Riks solutions in Fig. 13 and Supplementary Fig. S15, these fixed-state energy audits and path benchmarks support the discrete formulation across the $n_\theta = 12$ post-buckling response studied here.